\UseRawInputEncoding
\documentclass[lettersize,journal]{IEEEtran}
\usepackage{color,array,amsthm}
\usepackage{graphicx}   %Required for figure
\usepackage{verbatim} % Required for the comment environment
\usepackage{amsmath,amsfonts} %amsmath required for providing math formula environment like "align","gather","split","multline", amsfonts employed for providing special math symbols and fonts like "\mathbb","\mathfrak"
\usepackage{algorithm}  %providing an algorithm environment to wrap the entire description of the algorithm and add a title to the algorithm
\usepackage{algorithmic} % providing a algorithmic environment to specify the steps (e.g. "if","for", "while" ) of the algorithm within the algorithm environment.
\usepackage[caption=false]{subfig} % load subfig
\usepackage{textcomp} %providing additional symbols and notations like "\textcopyright{}","\textdegree{}"
\usepackage{stfloats} % Allowing insertion of floating bodies (such as figure or table environments) across columns in two-column documents (such as those created with the twocolumn option or the multicol package)
\usepackage{url}
\usepackage{cite} % Required for reference citation
\usepackage{makecell} %\\table, enble the "\makecell" command to nsert multiple lines of text in a cell.
\usepackage{tabularx} % Required for complex tables
\usepackage{booktabs} % Required for table Beautification like "\toprule","\midrule","\bottomrule"
\usepackage{multicol}
\usepackage{multirow}
\usepackage{hyperref}

\begin{document}
\title{UniRM: A Universal Large Model for Multiband 3D Radio Map Construction}

\author{
Xinyue~Jiang,~Tong~Li,~\IEEEmembership{Member,~IEEE},~Zhu~Xiao,~\IEEEmembership{Senior~Member,~IEEE},
Ke~Chen,\\~Shuai~Ma, Zhaocheng Wang,~\IEEEmembership{Fellow,~IEEE},~and~Keqin~Li,~\IEEEmembership{Fellow,~IEEE}

\thanks{Manuscript received XX XX 2025; revised XX XX 2025; accepted XX XX 2025.~This work was supported in part by the National Natural Science Foundation of China under Grant U22B2057, Grant U24A20247, Grant 62471277 and Grant 62471270, in part by the Young Elite Scientists Sponsorship Program by CAST under Grant ZB2025-293, in part by the
Hunan Natural Science Foundation of China under Grant 2025JJ50351,
in part by the Key R\&D Program of Hunan Province under Grant 2024AQ2032,  in part by the Shenzhen Science
and Technology Program under Grant JCYJ20250604185802004, and in part by Guangdong Basic and Applied Basic Research Foundation  under Grant  2024A1515030028.~\textit{(Corresponding authors:~Tong~Li, Zhu~Xiao and Zhaocheng~Wang.)}

X.~Jiang, T.~Li and Z.~Xiao are with the College of Computer Science and Electronic Engineering, the Ministry of Education Key Laboratory of ``Fusion Computing of Supercomputing and Artificial Intelligence'', Hunan University, Changsha 410082, China, and also with  Shenzhen Research Institute, Hunan University, Shenzhen 518055, China~(e-mail:~\{xyuejiang,~tliay,~zhxiao\}@hnu.edu.cn).

S.~Ma and K.~Chen are  with  Peng Cheng Laboratory, Shenzhen 518066, China~(e-mail: \{mash01,~chenk02\}@pcl.ac.cn).

Z.~Wang is with the Department of Electronic Engineering, Tsinghua University, Beijing 100084, China~(e-mail: zcwang@tsinghua.edu.cn).

K.~Li is with the Department of Computer Science, State University of New York, New Paltz, NY 12561, USA~(e-mail: lik@newpaltz.edu).
}
}

\markboth{}%
{Shell \MakeLowercase{\textit{et al.}}: A Sample Article Using IEEEtran.cls for IEEE Journals}

\maketitle

\begin{abstract}
Radio maps play a crucial role in optimizing wireless network performance and configuration, providing insights into the spatial distribution of radio frequency signal power. Existing solutions often face challenges in generalizing and adapting across various environments, frequency bands, and vertical dimensions. To overcome these limitations, we propose UniRM, a universal large model designed for constructing multiband 3D radio maps. UniRM leverages large-scale pre-training and prompt learning techniques to accurately generate radio maps across diverse environments, altitudes, and frequency bands. Specifically, UniRM employs a UNet-based encoder-decoder architecture during pre-training to extract universal latent representations that capture shared features across different environmental conditions. A prompt learning module further enhances this by transforming auxiliary inputs, such as environmental descriptions, frequency bands, and altitudes, into discriminative embeddings, thereby enabling effective cross-domain generalization and ensuring robustness in unseen scenarios. Extensive experiments using a large, diverse dataset covering numerous scenarios demonstrate that UniRM outperforms state-of-the-art baselines by over 10\% in key metrics, including mean squared error, normalized mean squared error, root mean squared error, and peak signal-to-noise ratio. Notably, zero-shot evaluations highlight UniRM's strong ability to generalize to new environments without retraining. The code for UniRM is available at: \href{https://github.com/Shirleyue/UniRM}{https://github.com/Shirleyue/UniRM}.
\end{abstract}


\section{Introduction}

\IEEEPARstart{T}{he} rapid advancement of wireless networks has introduced a remarkable era of connectivity~\cite{li2023carbon}, facilitating a wide range of applications, including the Internet of Things (IoT)~\cite{qian2019internet}, vehicular networks~\cite{zheng2015heterogeneous}, low-altitude unmanned aerial vehicle (UAV) networks~\cite{galkin2017coverage}, and evolving cellular systems~\cite{ko2024edgeric}. To effectively enable these innovative services, thoughtful wireless resource management is essential to optimize spectrum use and promote user experience~\cite{pivoto2025comprehensive, zhang2025decision, huang2023safe, gong2025sttf}. Accurate path loss measurements are vital for effective resource management, as they directly influence signal quality and network performance. Unlike traditional methods that rely on costly and time-consuming field surveys, radio map (RM) technology provides a groundbreaking solution by estimating path loss using only location information~\cite{romero2024theoretical, romero2022radio}. This innovation streamlines the utilization of spectrum resources and enhances the adaptability of wireless networks in diverse and dynamic environments. As wireless networks continue to evolve, radio maps are poised to play a pivotal role in unlocking the full potential of next-generation wireless systems, fostering seamless connectivity and enabling more efficient, adaptive, and radio context-aware network management~\cite{zhou2024real, li2024radio, fang2024radio}.

\begin{figure}[tb]
    \centering
    \vspace{-3mm}
    \includegraphics[width=1\linewidth]{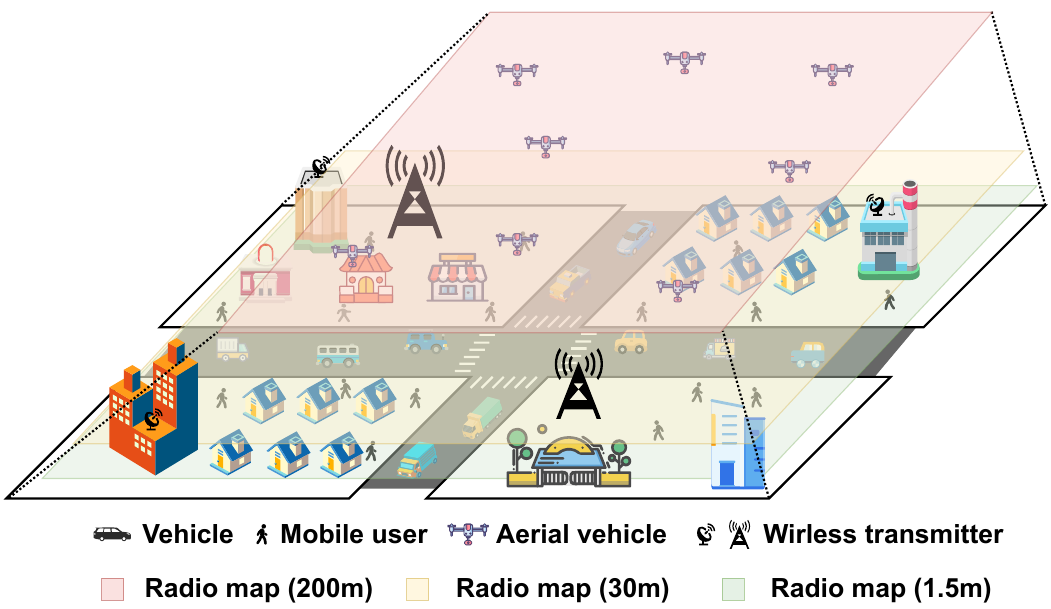}
    \vspace{-5mm}
    \caption{An illustration of radio maps. 3D radio maps depict the distribution of received signal strength across various heights, offering a comprehensive view of signal propagation behavior. This facilitates the design, deployment, and optimization of cellular, vehicular, and UAV networks.}
    \label{fig_radio_map}
    \vspace{-5mm}
\end{figure}

A radio map is a spatial visualization that captures the distribution of received signal strength or other radio frequency metrics across a given geographical area~\cite{zeng2024tutorial, chowdappa2018distributed, feng2023radio}, such as power spectral density, signal-to-noise ratio, or channel characteristics. As shown in \figurename~\ref{fig_radio_map}, these maps provide a comprehensive understanding of signal propagation behavior, facilitating the design, deployment, and optimization of various wireless networks. Notably, with the rapid proliferation of wireless devices and the increasing demand for heterogeneous services operating across a wide range of frequency bands, there is a growing need for constructing multi-band radio maps~\cite{li2024radiogat, SpectrumNet}. Such maps enable the simultaneous analysis of signal behavior across different frequency bands, which is crucial for enhancing spectrum utilization and facilitating intelligent spectrum management. Moreover, space-air-ground integrated networks have introduced new spatial dimensions to wireless communications, necessitating the development of three-dimensional (3D) radio maps~\cite{hu20233d, chen20253d, zhao20253d}. Unlike traditional two-dimensional representations, 3D radio maps offer a volumetric view of signal propagation, capturing variations in signal characteristics across horizontal and vertical dimensions. This three-dimensional perspective is especially critical for emerging applications such as UAV communications and the strategic deployment of aerial or satellite-based base stations. Therefore, constructing multi-band and 3D radio maps across diverse scenarios has become a key research problem.

With the rapid advancement of deep learning and data-driven techniques, several studies have explored the application of artificial intelligence (AI) models to address the challenge of constructing radio maps. Typically, these methods involve training neural networks that take as input a combination of building layouts, sparse signal strength measurements, and, in some cases, wireless transmitter configurations and output a predicted radio map for a given region. For example, Levie \emph{et al.}~\cite{RadioUNet} and Jiang \emph{et al.}~\cite{PEFNet} proposed UNet-based architectures designed for radio map estimation in urban environments. Similarly, Zhang \emph{et al.}~\cite{RME-GAN} utilized a generative adversarial network (GAN) to infer radio maps from sparse observations in complex city landscapes. More recently, Wang \emph{et al.}~\cite{RadioDiff} employed a generative diffusion model, leveraging the strengths of advanced generative modeling for improved accuracy in radio map construction. Despite the promising results achieved by these approaches, existing solutions still face notable limitations in generalizability and adaptability. \textbf{First}, their performance is often constrained to specific environments, particularly urban settings. Their limited ability to generalize across diverse scenarios, such as rural, indoor, or mixed terrains, stems from the absence of universal mechanisms for scenario alignment and feature adaptation. \textbf{Second}, these models typically focus on a single frequency band and a fixed altitude, overlooking the significant variations in propagation across different frequency bands and vertical dimensions. As a result, \emph{current AI-based approaches fall short of enabling universal 3D radio map construction across diverse environments and the full radio frequency spectrum}. Addressing these limitations is crucial for developing robust, scalable solutions that support future wireless networks, including space-air-ground integrated systems and multi-band, multi-layer communication architectures.

In this paper, we aim to develop a universal model for constructing 3D radio maps across diverse scenarios and frequency bands. In practice, developing such a model poses two fundamental technical challenges. The \textbf{first} challenge is designing a general neural network framework capable of handling highly diverse data distributions. Radio propagation patterns vary significantly depending on the environment, such as urban, rural, or indoor settings, as well as the operating frequency band. These variations make it difficult for a small model to generalize effectively across all conditions. The \textbf{second} challenge lies in efficiently utilizing and aligning various environmental and metadata information. While auxiliary inputs, such as building layouts, frequency bands, and altitudes, are typically available, they are abstract and non-trivial to integrate in a way that provides meaningful guidance for accurate radio map construction.

To address these challenges, we proposed UniRM, a universal large model for multiband 3D radio map construction, which explores the power of large-scale pre-training and prompt learning to generate accurate radio maps across a wide range of scenarios, altitudes, and frequency bands. We leverage a comprehensive, large-scale dataset encompassing tens of environmental scenarios, frequency bands, and altitudes. Such rich diversity helps the model learn generalized features robust to changes in spatial and spectral domains. Specifically, we adopt a pre-training and prompt learning framework to enhance the scalability and adaptability of UniRM to solve the \textbf{first} challenge. A general UNet-based encoder-decoder architecture is employed during pre-training to extract universal latent representations, capturing commonalities across disparate environments. Moreover, we design an innovative prompt learning module that transforms abstract inputs, such as environmental descriptions, frequency bands, and height information, into discriminative prompt embeddings to solve the \textbf{second} challenge. This module identifies and aligns underlying shared patterns across domains, dynamically adapting to different distributions and enabling more effective cross-domain generalization. UniRM functions as a universal model capable of reconstructing 3D radio maps across a broad frequency band through these designs. Our approach enables the construction of scalable, accurate, and flexible radio maps in next-generation wireless networks. 

Our contributions can be summarized as follows:

$\bullet$ We propose UniRM, a universal large-scale model for constructing multiband 3D radio maps. UniRM harnesses the power of large-scale pre-training and prompt learning to generate accurate radio maps across various environments, altitudes, and frequency bands. To the best of our knowledge, UniRM is the first large model to integrate pre-training and prompt learning within a unified framework designed explicitly for multiband 3D radio map generation.
    
$\bullet$ UniRM adopts a pre-training and prompt learning framework to enhance scalability and adaptability. During the pre-training phase, a general UNet-based encoder-decoder architecture is employed to learn universal latent representations that capture shared features across various environments. A prompt learning module is designed to incorporate abstract auxiliary information. This module transforms auxiliary information inputs, such as environmental descriptions, frequency bands, and altitude, into discriminative prompt embeddings. By identifying shared patterns across different domains, the module enables more effective cross-domain generalization, making UniRM robust to diverse and unseen scenarios.

$\bullet$ We conduct extensive experiments to evaluate the generalizability and adaptability of UniRM. To this end, we utilize a comprehensive, large-scale radio map dataset comprising tens of environmental scenarios, frequency bands, and altitudes, including dense urban, ordinary urban, rural, suburban, mountainous, forest, desert, grassland, island, ocean, and lake environments. The experimental results demonstrate that UniRM outperforms state-of-the-art baselines by over 10\% in terms of mean squared error (MSE), normalized mean squared error (NMSE), root mean squared error (RMSE), and peak signal-to-noise ratio (PSNR). Furthermore, zero-shot experiments reveal UniRM's remarkable ability to generalize to unseen environments without additional training. 

The remainder of this paper is organized as follows. In Section~\ref{Related_work}, we present the related work and preliminaries, in which Section~\ref{formulation} presents the problem formulation. Following that, we elaborate on the methodology in Section~\ref{methodology}.  Section~\ref{evaluation} provides the evaluation and result discussion. Finally, Section~\ref{conclusion} concludes the paper.

\section{Related Work and Preliminaries}
\label{Related_work}

In this section, we will provide an overview of existing radio map construction methods, alongside a discussion of large-scale models and prompt learning techniques. Additionally, we present a mathematical formulation of the problem.

\subsection{Radio Map Construction}
Traditional radio map construction methods can be broadly classified into physical model-based and interpolation methods. Physical model-based methods rely on predefined signal propagation or channel models \cite{slam_jsc,8648450, model_Based_jsc}. For instance, Lee \emph{et al.}~\cite{MBI} proposed a log-distance path loss model for Wi-Fi radio map generation. Alternatively, interpolation methods predict unknown values based on the spatial correlation of sparse measurement points without assuming a specific propagation model. A common interpolation technique is the radial basis function (RBF) method \cite{RBF}, which constructs radio maps by fitting observed data using a combination of radially symmetric basis functions, such as Gaussian, multiquadric, or spline functions. Another interpolation approach is inverse distance weighted (IDW) interpolation \cite{IDW}, which relies on spatial distance weights for constructing radio maps. The ordinary Kriging method \cite{kriging} is also widely used, estimating radio maps by minimizing the variance of the estimation error. Some studies combine physical model assumptions with interpolation techniques to construct radio maps. For example, Bazerque \emph{et al.}~\cite{model_interpolation} developed an interpolation method grounded in a propagation model to generate radio maps. 

The recent success of AI models in wireless networks has sparked a growing interest in AI-based radio map construction~\cite{sparse_gan_jsc}. AI-based models are data-driven, automatically learning patterns of signal propagation, which overcome the limitations of fixed-model paradigms in physical model-based approaches. For instance, Li \emph{et al.}~\cite{sparse_gan_jsc} introduced a sparsely self-supervised generative adversarial network (SS-GAN) that generates radio frequency maps from irregularly distributed measurement samples. Similarly, in \cite{RadioUNet, PMNet, PEFNet}, UNet-based models were used to construct 2D radio maps in urban environments. Hu \emph{et al.}~\cite{swin_unet} proposed Loc-SwinUNet, a deep learning model combining UNet and Swin Transformer architectures, to generate radio maps in urban areas. Liu \emph{et al.}~\cite{11066175} presented WiFi-Diffusion for achieving fine-grained WiFi radio map estimation using diffusion models.
Despite the promising results of AI-based radio map construction methods, they face several critical limitations. First, most models are trained on specific scenarios and struggle to generalize to other scenarios with different propagation characteristics. Second, existing solutions often target isolated frequency ranges, typically sub-6 GHz, neglecting other frequency-dependent propagation physics. Finally, with the advent of 6G wireless networks, 3D coverage is increasingly vital for integrated space-air-ground communications. Motivated by these limitations, we propose leveraging a universal large model to address the complexities of constructing multi-band 3D radio maps.

\subsection{Large Model and Prompt Learning}
Large AI models, known as foundation models, have demonstrated exceptional performance across diverse domains, primarily due to their powerful representation learning capabilities and strong generalization capabilities. Foundation models such as GPT~\cite{radford2019language}, BERT~\cite{devlin2018bert}, and Vision Transformers (ViT)~\cite{dosovitskiy2020image} leverage large-scale pre-training to serve as universal feature extractors, enabling effective adaptation to various downstream tasks with minimal fine-tuning. In the field of wireless communications, several large AI models have also been developed to enhance system intelligence and efficiency. For instance, Zhang et al.~\cite{10681129} proposed an integrated air-ground edge-cloud framework that utilizes large models as edge nodes for distributed data processing and small model computation. Similarly, Jiang et al.~\cite{10558819} introduced LAM-SC, a LAM-based semantic communication framework that splits the original image into different semantic segments using universal semantic knowledge. These developments, along with other notable works~\cite{10638533,10670195}, underscore the growing trend of utilizing large AI models to enhance communication technologies.

Prompt learning has emerged as an effective and efficient approach for leveraging large pre-trained models without requiring full model retraining. This approach has achieved superior performance in large models~\cite{prompt_1,prompt_2,prompt_3,shen2024multitask,yao2023visual,yao2024cpt}. Instead of updating the entire model, prompt learning introduces task-specific guidance to steer the universal model toward solving targeted tasks~\cite{sohn2023visual,gao2022visual,shen2024multitask,zhu2023visual}. Our work employs a pre-training and prompting framework to equip the model with general-purpose capabilities, ensuring it is adaptable to diverse scenarios, frequency bands, and heights. This design facilitates transfer learning across various scenarios, enhancing the scalability of multi-band and 3D radio map construction.

\begin{figure*}[tb]
    \centering
    \vspace{-3mm}
    \includegraphics[width=0.9\linewidth]{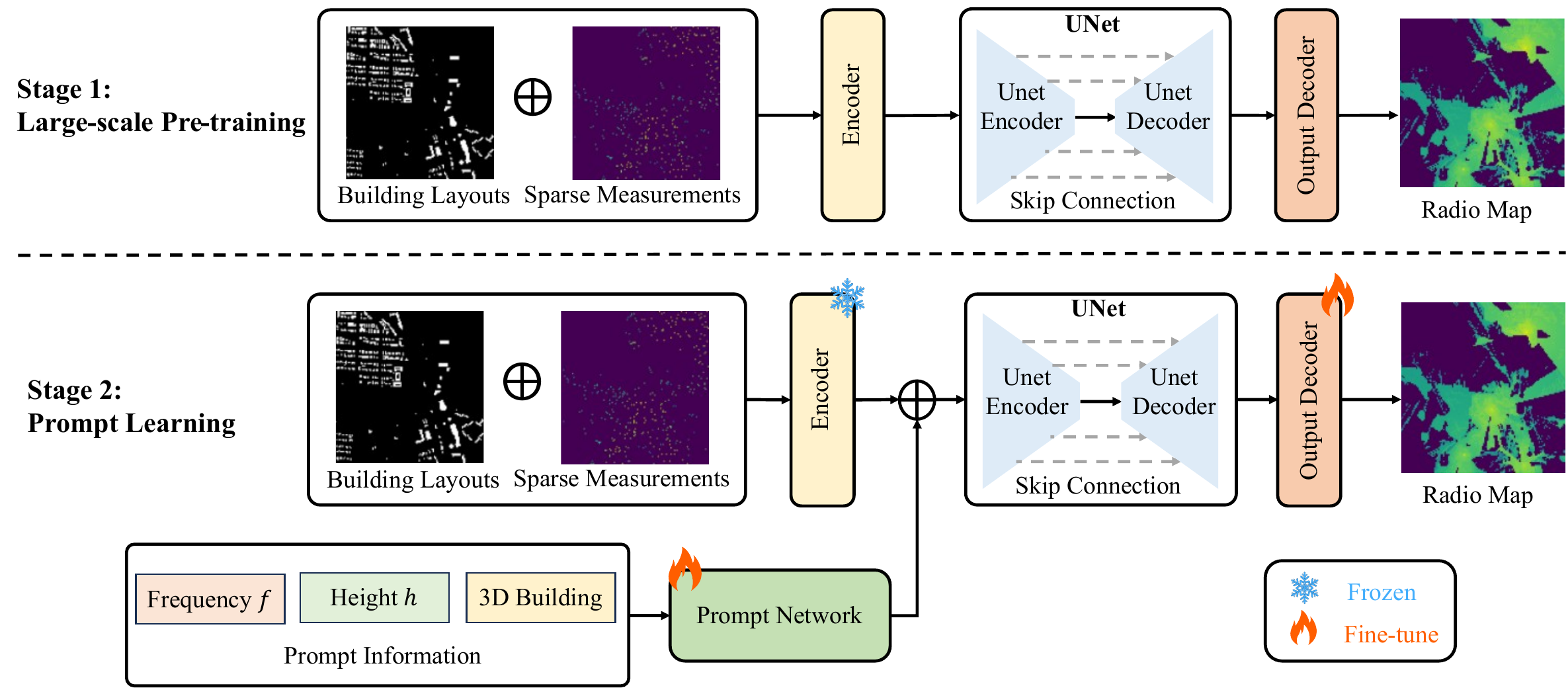}
    \vspace{-3mm}
    \caption{The overview of the architecture of UniRM, which consists of two stages: (i) Large-scale pre-training. (ii) Prompt learning.}
    \vspace{-3mm}
    \label{fig_network_overview}
\end{figure*}

\subsection{Problem Formulation}
\label{formulation}

The radio map construction aims to estimate the fine-resolution radio map from sparse observations. We consider a geographical region uniformly discretized into $W \times L$ grids, with $N_t$ transmitters deployed within the area. Here, $W \times L$ refers to the number of discretized grids. The region is attributed with geographic map with building information, depicted as $\mathbf{B}_{3D}\in \mathbb{R}^{W \times L \times H}$, where $b(x_i,y_i,h_i)=1, \forall b(x_i,y_i,h_i) \in \mathbf{B}_{3D}$ indicates the existence of a building at grid location $(x_i,y_i)$ and height $h_i$. Instead of knowing the fine-resolution radio map of the whole area, each region only observes a set of $\mathcal{K}=\left\{P\left(x_{1}, y_{1},h_1\right), P\left(x_{2}, y_{2},h_2\right), \cdots, P\left(x_{K}, y_{K},h_K\right)\right\}$ sparse samples collected from sensors. Each sample $P\left(x_{k}, y_{k},h_k\right)$ represents the average large-scale receive signal strength within the corresponding grid cell at grid location $\left(x_{k}, y_{k},h_k\right)$. This formulation focuses on reconstructing grid-level propagation characteristics from limited measurements.

The objective of multi-band 3D radio map construction is to train a model $\mathcal{D}$ with parameters $\theta$ to estimate fine-resolution radio maps at various frequency bands and heights, based on sparse measurements and scenario information. The model $\mathcal{D}$ is trained by minimizing the difference between the reconstructed radio map $\hat{\mathbf{P}}_{f,h} \in \mathbb{R}^{W \times L} $ and the ground truth $\mathbf{P}_{f,h}\in \mathbb{R}^{W \times L}$. The problem of multi-band 3D radio map construction can be formulated as
\begin{equation}
\label{eq_obj}
\begin{aligned}
&\min_{\theta} \quad \mathcal{L}(\hat{\mathbf{P}}_{f,h}, \mathbf{P}_{f,h}) , \\
&\text{s.t.} \quad \hat{\mathbf{P}}_{f,h} = \mathcal{D}_{\theta}(\mathcal{K},\mathbf{B}_{3D},f,h),
\end{aligned}
\end{equation}
where $h,f$ are the height and frequency of interests.  $\hat{\mathbf{P}}_{f,h}$ is the estimated radio map at height $h$ with frequency $f$. $\mathbf{B}_{3D}\in \mathbb{R}^{H \times W \times L}$ is the 3D building information incorporating building projections at different heights.

\section{Methodology}
\label{methodology}
In this section, we will provide a detailed explanation of the proposed UniRM. First, we will present an overview of pre-training and the prompt learning framework. After that, we will describe the architectural design of the base model used for large-scale pre-training. Finally, we will explain in the prompt learning stage, including the design and integration with domain-specific knowledge. 

\subsection{Pre-training and Prompt Learning Framework}

We aim to propose a universal large model to handle radio map construction across diverse scenarios, frequency bands, and heights, which requires addressing significant deviations of various data distributions. To achieve this, UniRM leverages a pre-training and prompt learning framework, resulting in a universal radio map construction model, UniRM. Fig.~\ref{fig_network_overview} illustrates the overview of the UniRM, which consists of two stages as follows.

\textbf{Large-scale pre-training}. UniRM is first pre-trained on a large corpus of radio map data encompassing various scenarios, frequency bands, and heights, enabling the model to learn generalizable propagation patterns and transferable feature representations to unseen cases.

\textbf{Prompt learning}. UniRM leverages a prompt network for exploiting the underlying patterns. Prompts are generated based on high-level auxiliary knowledge such as building height, signal frequency, and 3D structural information. These prompts guide the network to adapt its inference process, enabling rapid and efficient adaptation while preserving its generalization capabilities.

\subsection{Base Model}
The base model of UniRM is built upon a UNet-style encoder-decoder architecture, enhanced with residual blocks and integrated with a self-attention mechanism to capture both local and global dependencies in radio signal propagation. 

\subsubsection{Encoder-Decoder Structure}
As depicted in Fig.~\ref{fig_network_overview}, the base model consists of three components: (i) a shallow Encoder for input projection, (ii) a deep UNet Encoder-Decoder backbone for hierarchical feature processing, and (iii) a shallow Output Decoder for output construction.

\begin{figure}[tb]
    \centering
    \vspace{-3mm}
    \includegraphics[width=1\linewidth]{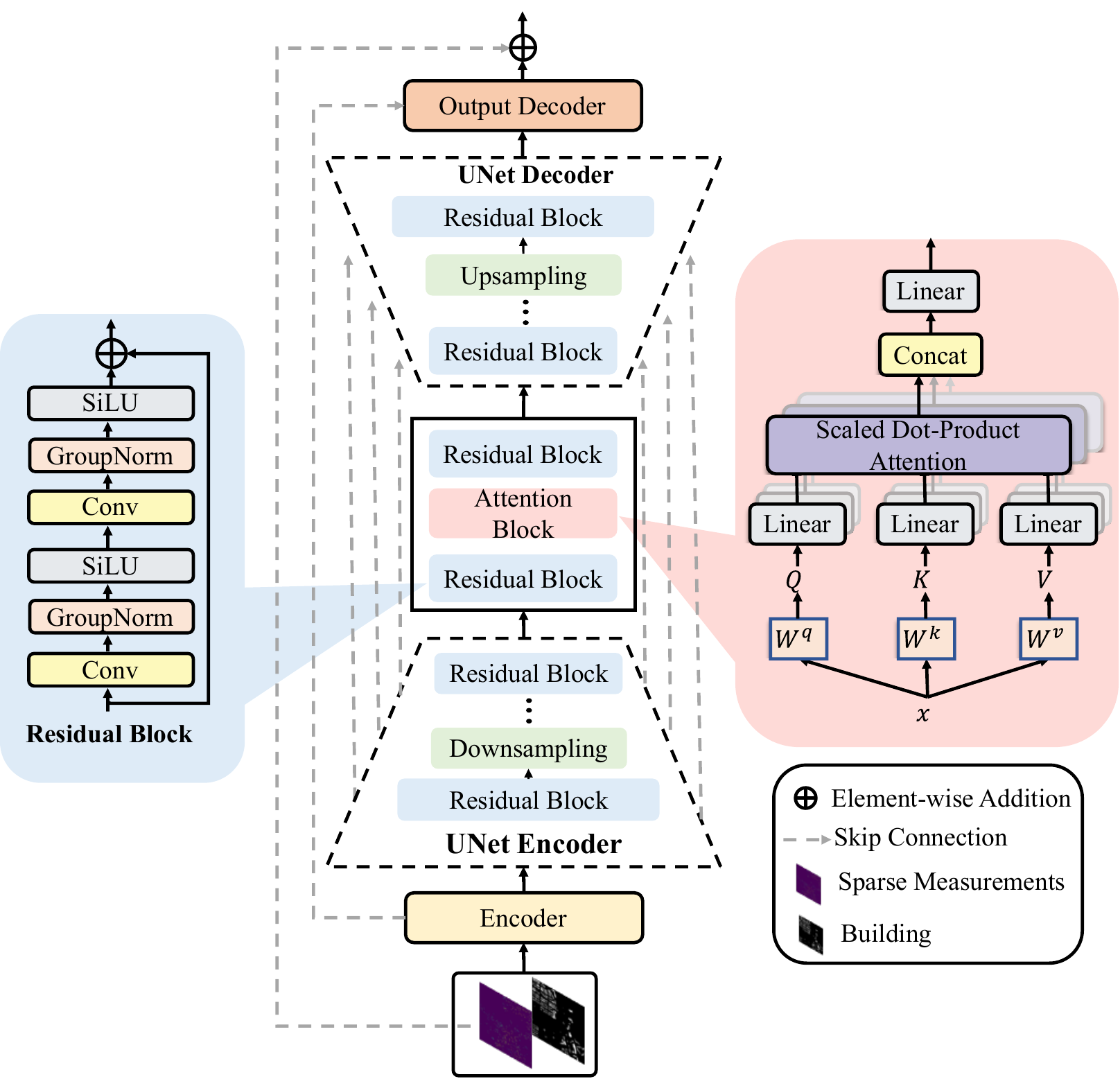}
    \vspace{-3mm}
    \caption{Detailed structure of the base model in UniRM. The model takes sparse measurements and building layout as input and outputs a fine-resolution radio map. It is built upon a U-Net architecture with residual and attention blocks to enhance spatial feature extraction and long-range dependencies.}
    \label{fig_network_detail}
    \vspace{-3mm}
\end{figure}

The UNet Encoder-Decoder architecture is depicted in Fig.~\ref{fig_network_detail}. This symmetric structure captures features at multiple scales while preserving spatial details through skip connections. The encoder progressively reduces spatial resolution to extract hierarchical features, while the decoder reconstructs high-resolution representations through upsampling and the integration of these features. To strengthen representational capacity and support intense networks, we employ residual convolutional blocks \cite{ResNet}. Each residual block contains stacked convolutional layers, followed by Group Normalization \cite{groupNorm} and SiLU activation \cite{SiLU}, with skip connections to improve gradient flow and training stability.

The Encoder, situated before the UNet backbone, comprises a series of standard convolutional layers that transform raw inputs, i.e., sparse measurements and building layouts, into an embedded feature representation. Similarly, the output decoder, positioned after the UNet, utilizes convolutional layers to transform high-level features into the final dense radio map prediction. This overall design promotes enhanced model expressivity, stable gradient propagation, and improved handling of complex input-to-output mappings.

\subsubsection{Self-Attention Mechanism}
While convolutional layers effectively capture local features, their limited receptive field can restrict the model's ability to understand long-range dependencies, which are crucial for accurately modeling signal propagation in scenarios. To address this, UniRM incorporates a scaled dot-product self-attention block within the encoder-decoder pathway, as illustrated in Fig.~\ref{fig_network_detail}. The attention mechanism allows the model to compute feature-level dependencies between all spatial locations in the feature map, enhancing its ability to model global interactions:
\begin{equation}
\label{eq_attn}
    \text{Attention}(Q,K,V) = \text{softmax}\left(\frac{Q K^{T}}{\sqrt{d_k}}\right)V,
\end{equation}
where $Q,K,V$ are the query, key and value, which can be obtained through the linear transformation of the input features $X$ as follows,
\begin{equation}
    Q=XW_Q,
\end{equation}
\begin{equation}
    k=XW_K,
\end{equation}
\begin{equation}
    V=XW_V,
\end{equation}
where $W_Q,W_K,W_V$ are the projection weights~\cite{attention}. The self-attention mechanism enables context-aware feature aggregation, allowing spatial locations to attend to semantically relevant regions adaptively. Combining UNet's spatial hierarchy and the attention module's global reasoning ensures effective representation learning for large-scale radio map modeling.

The base model is pre-trained on a large-scale radio map dataset comprising various scenarios, frequency bands, and heights. The training objective minimizes the mean squared error (MSE) between the prediction $\hat{\mathbf{P}}$ and ground truth $\mathbf{P}$:
\begin{equation}
\mathcal{L}_{\text{MSE}} = \frac{1}{N} \sum_{i=1}^N |\hat{\mathbf{P}}_i - \mathbf{P}_i|^2.
\end{equation}

\begin{figure}[tb]
    \centering
    \includegraphics[width=1\linewidth]{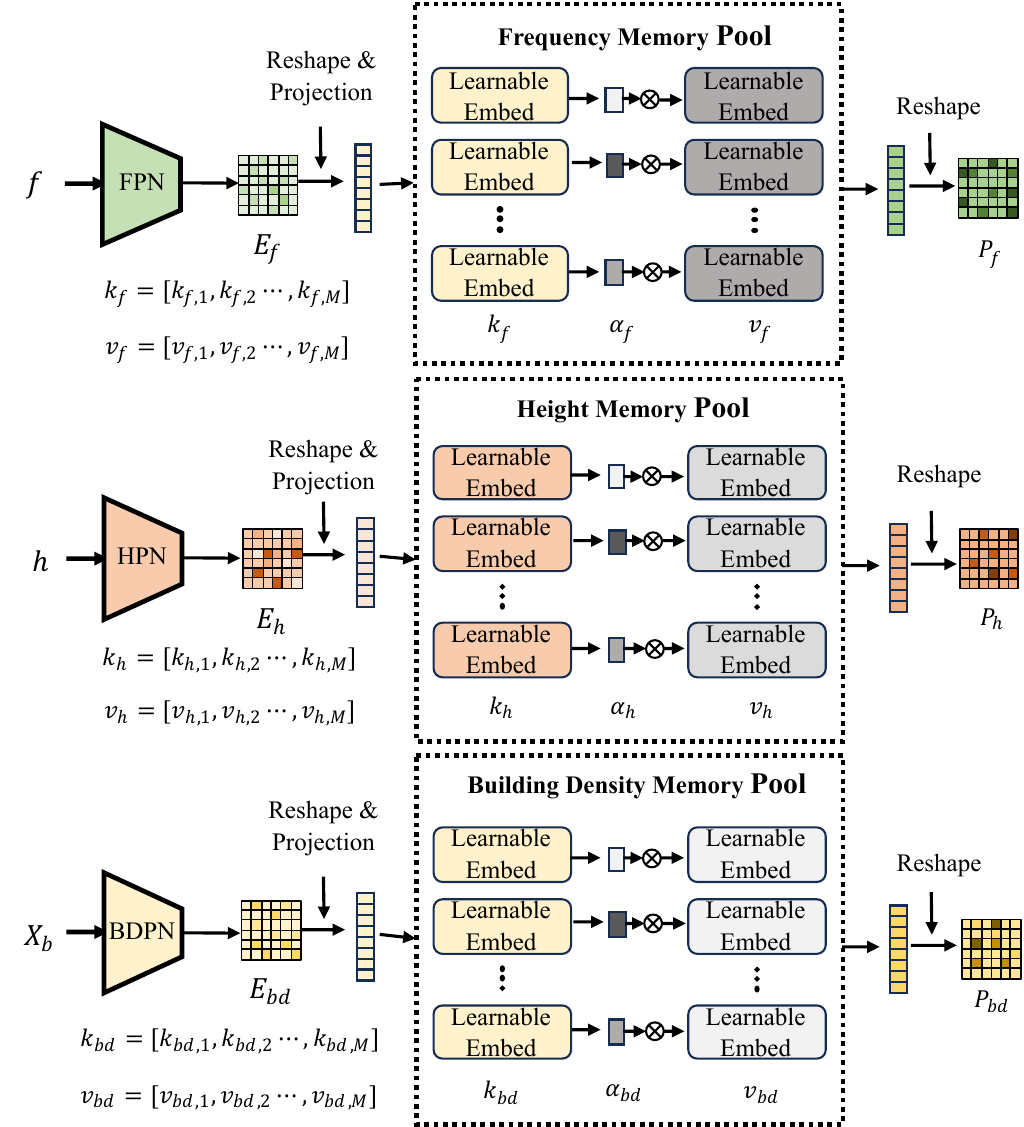}
    \vspace{-3mm}
    \caption{Illustration of the prompt generation process. Given the frequency $f$, height $h$, and building map $X_b$ inputs, UniRM extracts features using three knowledge extraction networks, namely FPN, HPN, and BDPN, and generates prompts via their respective memory pools. }
    \vspace{-3mm}
    \label{mem_network}
\end{figure}

\subsection{Prompt Learning}
The radio map distributions differ across scenarios, frequency bands, and heights in radio map construction tasks. The key is identifying and aligning underlying related patterns to achieve generalization across data distribution deviation. Prompt learning is a powerful strategy to enhance the generalization of large models by injecting auxiliary knowledge or task-specific cues into the learning process. Instead of retraining the model for each new condition, prompt learning introduces a small set of learnable or crafted prompts that steer the model's behavior under varying inputs or conditions. We adapt this paradigm to radio map construction. As illustrated in Fig.~\ref{mem_network}, the prompt network takes auxiliary information, i.e., frequency, receiver height, and 3D building density as inputs, and generates distribution-aware prompt embeddings through a memory-based mechanism. These embeddings are fused with encoder features to provide context-aware guidance for radio map construction tasks. This design allows UniRM to adapt to various unseen frequencies, heights, and scenarios.

\subsubsection{Memory-based Prompt Generation}

The core objective of our prompt generation module is to produce adaptive prompts that enable robust generalization across diverse scenarios, frequency bands, and heights. Unlike using static and pre-defined embeddings, our approach dynamically generates customized prompts tailored to specific input patterns. This adaptability is achieved through memory networks~\cite{memory} that learn and retrieve domain-specific knowledge.

We maintain a memory pool organized in a key-value structure, where keys $K$ represent prototypical input patterns and values $V$ store the corresponding knowledge representations learned during training. Given an input $x$, we first project it into the memory space and compute its similarity with all memory keys. The prompt embedding is then generated as an attention-weighted combination of the matched memory values. The memory network can be formulated as follows,
\begin{equation}\label{eq_mem}
    \text{Memory}(x)=\sigma(\text{tanh}(W_{proj}x)\cdot K^{T})\cdot V,
\end{equation}
where $W_{\text{proj}}$ is a learnable projection matrix, $\sigma$ is the softmax operator for attention-based weighting, and $(K, V)$ are jointly optimized memory parameters. This process retrieves the most relevant knowledge from the memory pool and fuses it with the original prompt embedding, resulting in a customized, distribution-aware prompt. Thus, inputs with similar propagation patterns are encouraged to generate similar prompts, while distinct inputs obtain specialized prompts tailored to their characteristics. Compared with static prompts, our memory-based design enables UniRM to dynamically adapt to new scenarios, frequency bands, and receiver heights, thereby improving generalization across various radio environments.

\subsubsection{3D Building Environment Extraction}
Buildings have a profound influence on radio propagation by inducing reflection, diffraction, and shadowing. We define 3D building density as a primary factor in characterizing environment-specific propagation complexity. High-density urban areas typically exhibit rich multipath effects and higher signal attenuation, whereas open environments, such as lakes or plains, display simpler propagation behavior.

We employ a build density prompt network (BDPN) with multi-scale convolutions to capture building density. Convolutions with different kernel scales enable the perception of building information of different sizes and dimensions. The input 3D buildings $X_{b} \in \mathbb{R}^{C \times W \times H}$ of BDPN are building projections at various heights; each channel of $X_{b}$ represents the spatial building information at a specific height. The 3D building density extraction process is modeled in Eq.(\ref{eq_bd}).
\begin{equation}\label{eq_bd}
E_{bd} = \sum_{i=1}^{3} \text{Conv}_{k=2^i+1}(X_b),
\end{equation}
where $\text{Conv}_{k=2^i+1}$ denotes a convolutional layer with a kernel size of $2^i+1$, and $\sum$ represents feature addition. $E_{bd}$ is the building density extracted by BDPN. Using multi-scale kernels enables BDPN to capture fine-grained and coarse-scale structural variations effectively. The extracted 3D building density reflects the environment-specific complexity of propagation.

The extracted 3D building density, $E_bd$, is further refined via a memory pool to retrieve and assemble effective prompt embeddings from historical knowledge. The memory pool of building density is defined as follows,
\begin{equation}
    M_{bd}=\left\{\left(k_{bd, 0}, v_{bd, 0}\right), \ldots,\left(k_{bd, M-1}, v_{bd, M-1}\right)\right\}, 
\end{equation}
where $M$ is the number of memory slots, all $k$ and $v$ are learnable parameters. Subsequently, useful building prompts are generated based on these optimized memories, which involves using the representations of building density properties as queries to extract valuable memory knowledge, i.e., pertinent embeddings from the memory pool. The overall procedure is illustrated in Fig.~\ref{mem_network} and can be formulated as follows,
\begin{equation}
P_{bd} =\sum_{i=1}^{M} \alpha_{bd,i}\cdot v_{bd,i},\, \alpha_{bd,i}=\sigma(E_{bd}\cdot k_{bd,i}^{T}),
\end{equation}
where $\sigma$ is the softmax function for adaptive weights assignment. $E_{bd}$ represents the extracted building knowledge related to the scenario. $P_{bd}$ is the final building prompt embedding.

\subsubsection{Frequency Propagation Knowledge Extraction}

Radio frequency directly affects signal propagation loss, diffraction, and penetration. We transform scalar frequency inputs into physically meaningful representations, utilizing domain knowledge to generalize across different frequency bands. We design a frequency prompt network (FPN) to capture frequency-related latent patterns. FPN consists of two stages. \textit{i)} A scalar frequency is converted into a frequency-space signal loss matrix with physical significance. \textit{ii)} A convolutional encoder to extract spatial-frequency patterns from the estimated propagation loss matrix.
 
Radio propagation follows path models, such as the Friis transmission equation~\cite{Friis}. The free space path loss can be formulated as,
 \begin{equation}\label{eq_fspl}
    FSPL(f,d) = 20\log_{10}(d) + 20\log_{10}(f)+C,
\end{equation}
where $f$ is frequency and $d$ is the propagation distance, and $C$ is the unit convert constant. According to Eq.(\ref{eq_fspl}), radio propagation loss varies at different frequencies. Due to propagation loss, the received signal strengths vary at different frequencies in the same scenario and at the same location.

Inspired by the propagation law, we combine single-frequency values with the propagation model to generate valuable frequency-based spatial loss prompt information for constructing radio maps. In this way, the abstract frequency information is converted into information of actual physical value. Although the transmitter's location is unknown, signal propagation at different frequencies adheres to the inherent laws of propagation. A rough estimation of the propagation characteristics suffices for model generalization. Thus, we propose a method for calculating the frequency-space propagation loss based on existing sparse samples. 

Let $\mathbf{P} \in \mathbb{R}^{W \times L}$ denote the received signal strength matrix in the space, where $P_{i,j}$ denotes the received signal strength at position $(x_i,y_j)$.
Given a frequency $f$ and a sparse sample set $\mathcal{K}=\left\{\left(x_{k}, y_{k}\right) \mid P(x_k, y_k)\right\}$, we construct a virtual transmitter set by selecting the top-\textit{N} maximum power observations: 
\begin{equation}
\mathcal{T}=\left\{\left(x_{n}^{t}, y_{n}^{t}\right) \mid P_{n}^{\max }=\arg \max _{\mathcal{K}}^{(n)} P(x, y)\right\}.
\end{equation}
For each virtual source $\left(x_{n}^{t}, y_{n}^{t}\right) $, we compute relative distance matrix
\begin{equation}
\mathbf{D}_{n} = \left[\sqrt{(x_i-x_{n}^{t})^2 + (y_i-y_{n}^{t})^2}\right]_{W \times L}.
\end{equation}
Next, we model frequency-spatial path loss
\begin{equation}
\mathcal{L}(f, \mathbf{D}_{n})=20\log_{10}( \mathbf{D}_{n})+20\log_{10}(f)+C,
\end{equation}
where $C$ is the unit conversion constant. Thus, we integrate the frequency propagation characteristics of $N$ virtual transmitters and generate the frequency-dependent signal strength feature.
\begin{equation}
\label{eq_fre_pwer}
\tilde{\mathbf{P}}=\frac{1}{N}\sum_{n=1}^{N} (P_n-\mathcal{L}(f, \mathbf{D}_{n})),
\end{equation}
where $P_n$ is the observed received signal strength associated with the $n$-th virtual transmitter, and $\tilde{\mathbf{P}}$ is the frequency-dependent signal strength feature. Importantly, Eq.(\ref{eq_fre_pwer}) is not intended as a strict propagation equation, but rather as a frequency-aware feature transformation that encodes relative attenuation patterns. The feature matrix $\tilde{\mathbf{P}}$ is used as prompt knowledge to enhance UniRM's frequency adaptability.

The process mentioned above converts a given frequency value into a frequency-based spatial signal strength matrix. After that, we adopt a convolution network to capture frequency-spatial features and encode them as frequency-based knowledge, depicted as $E_f$, to guide radio map construction. The frequency-based knowledge $E_f$ is refined through a memory pool to retrieve and assemble effective prompt embeddings from historical knowledge. The memory pool of frequency propagation knowledge can be defined as follows,
\begin{equation}
    M_{f}=\left\{\left(k_{f, 0}, v_{f, 0}\right),\left(k_{f, 1}, v_{f, 1}\right), \ldots,\left(k_{f, M-1}, v_{f, M-1}\right)\right\}, 
\end{equation}
where $M$ is the number of memory slots, all $k$ and $v$ are learnable parameters. Subsequently, useful frequency prompts are generated based on these optimized memories. This involves using the representations of frequency propagation properties as queries to extract valuable memory knowledge, i.e., pertinent embeddings from the memory pool. Fig.~\ref{mem_network} illustrates the process and is formulated as follows,
\begin{equation}
P_{f} =\sum_{i=1}^{M} \alpha_{f,i}\cdot v_{f,i},\, \alpha_{f,i}=\sigma(E_{f}\cdot k_{f,i}^{T}),
\end{equation}
where $E_f$ represents the extracted knowledge related to frequency. $P_{f}$ is the final frequency prompt embeddings guiding the construction model.

\subsubsection{Height Information Extraction}
Propagation loss and building density vary with different heights. The given height information is utilized in two aspects. We calculate the propagation loss differences caused by height variations. We define $h_0$ as the reference height (set to the transmitter altitude). Based on Eq.(\ref{eq_fspl}), the propagation loss variation at height $h$ relative to the reference height $h_0$ can be expressed as
 \begin{equation}
    \mathcal{L}(h)=20\log_{10}(\frac{h}{h_0}).
\end{equation}
Thus, when height information is available as prompt knowledge, we augment Eq.(\ref{eq_fre_pwer}) to incorporate 3D height-related propagation effects, yielding
\begin{equation}
\label{eq_hfloss}
\tilde{\mathbf{P}}=\frac{1}{N}\sum_{n=1}^{N} (P_n-\mathcal{L}(f, \mathbf{D}_{n})-\mathcal{L}(h)).
\end{equation}
Eq.(\ref{eq_hfloss}) ensures that variants in propagation loss due to different receiver heights are captured. While it assumes line-of-sight (LOS) conditions, the non-line-of-sight (NLOS) effects caused by building blockage and shadowing are addressed separately through the building density embedding in Eq.(\ref{eq_bd}). Therefore, UniRM integrates both height-dependent and environment-dependent propagation characteristics.  

Building information may differ at different heights. We obtain the building information at a specific height and then apply multi-scale convolutions to extract the building density. The height information extraction is formulated as follows:
\begin{equation}
E_h = \sum_{i=1}^{3} \text{Conv}_{k=2^i+1}((X_h),
\end{equation}
where $X_h$ is the building information at height $h$. This height-aware representation captures both the spatial geometry and the elevation-induced signal variation. The extracted height information is further refined via a memory pool to retrieve and assemble effective prompt embeddings from historical knowledge. The memory pool of height propagation knowledge can be defined as follows:
\begin{equation}
    M_{h}=\left\{\left(k_{h, 0}, v_{h, 0}\right),\left(k_{h, 1}, v_{h, 1}\right), \ldots,\left(k_{h, M-1}, v_{h, M-1}\right)\right\}, 
\end{equation}
where $M$ is the number of memory slots, all $k$ and $v$ are learnable parameters. Subsequently, useful height prompts are generated based on these optimized memories. This involves using the representations of height information as queries to extract valuable memory knowledge, i.e., pertinent embeddings from the memory pool. It can be formulated as follows:
\begin{equation}
  P_{h} =\sum_{i=1}^{M} \alpha_{h,i}\cdot v_{h,i},\, \alpha_{h,i}=\sigma(E_{h}\cdot k_{h,i}^{T}),
\end{equation}
where $E_h$ represents the extracted knowledge related to height. $P_{h}$ is the final height prompt embeddings guiding the construction model.

The final set of prompts $P_{bd}, P_f, P_h$ is injected into the encoder-decoder architecture (Recall Fig.~\ref{fig_network_overview}) to provide adaptive guidance for radio map construction. The design of independent prompt pathways allows the model to flexibly recombine scenarios, frequency, and height cues to suit different deployment scenarios and conditions.
 
\section{Performance Evaluations}
\label{evaluation}

\subsection{Datasets}
We evaluate the performance of the proposed large model UniRM in the SpectrumNet dataset \cite{SpectrumNet}. The SpectrumNet dataset has 94458 radio maps of various scenarios, frequency bands, and heights. As presented in Table \ref{tab_spectrum}, SpectrumNet comprises 15300 distinct geographical areas, encompassing eleven scenarios: grassland, island, ocean, lake, suburban, dense urban, rural, ordinary urban, desert, mountainous, and forest. The size of each area is 1.28km$\times$1.28km, with a spatial resolution of 10m, resulting in radio map images of size $128\times 128$. The radio maps are provided at three different heights for each area: 1.5m, 30m, and 200m above ground level, reflecting the radio maps for ground nodes, nodes at building heights, and aerial nodes, respectively. Additionally, SpectrumNet encompasses five different bands, ranging from 150 MHz to 22 GHz, which cover most of the working frequencies of wireless networks. In SpectrumNet, the received power values are normalized to the range $[0, 1]$ through linear transformation, where -120 dBm maps to 0 and 60 dBm maps to 1. This normalization facilitates stable training of neural networks. For metric computation and visualization, the values are inverse-normalized back to dBm to ensure that the evaluation is based on physical received signal strength data rather than color representations. 

\begin{figure*}[tb]
    \centering
    \vspace{-2mm}
    \subfloat[A building map and radio maps of different frequency bands in a lake scenario.]{
        \begin{minipage}[c]{1\linewidth}
            \centering
            \includegraphics[width=1.525in] {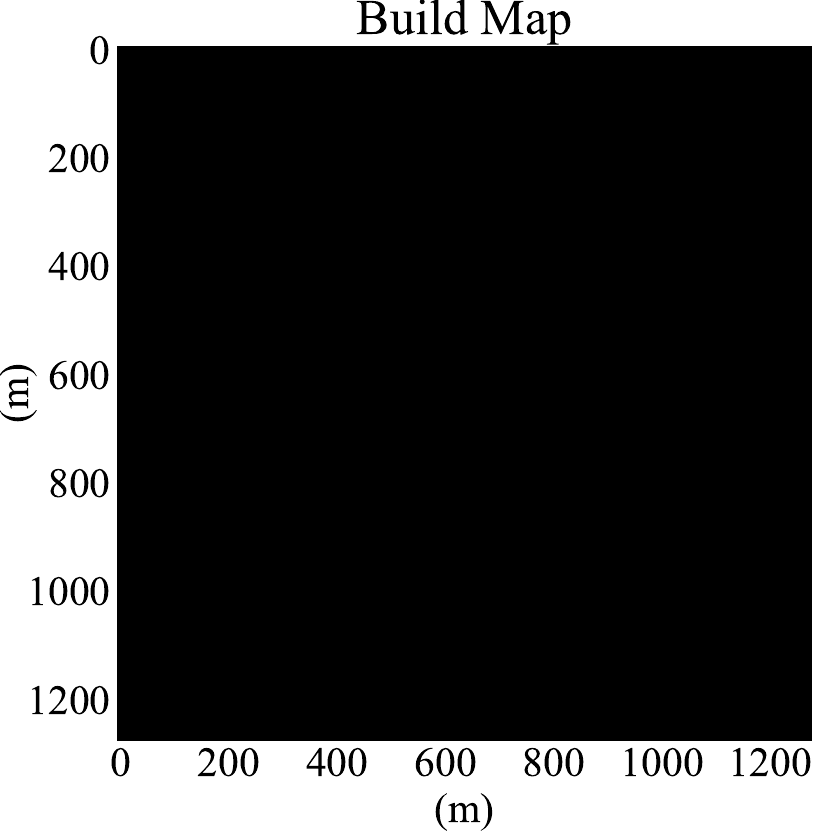} \hfill
            \includegraphics[width=1.82in] {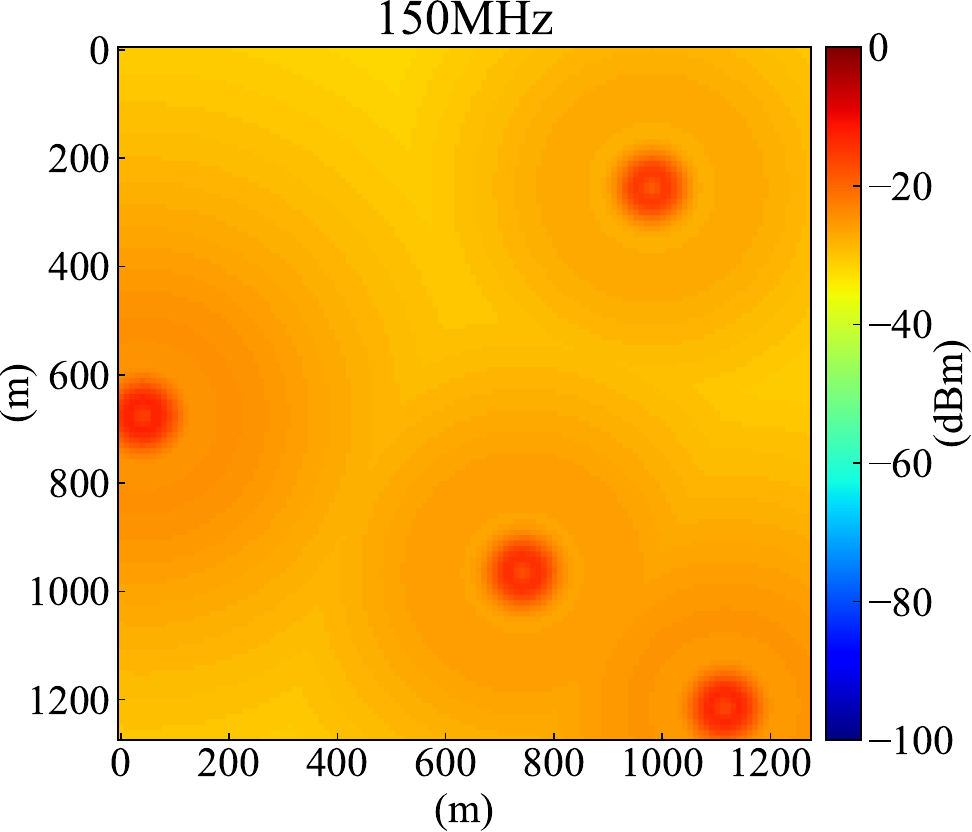} \hfill
            \includegraphics[width=1.82in] {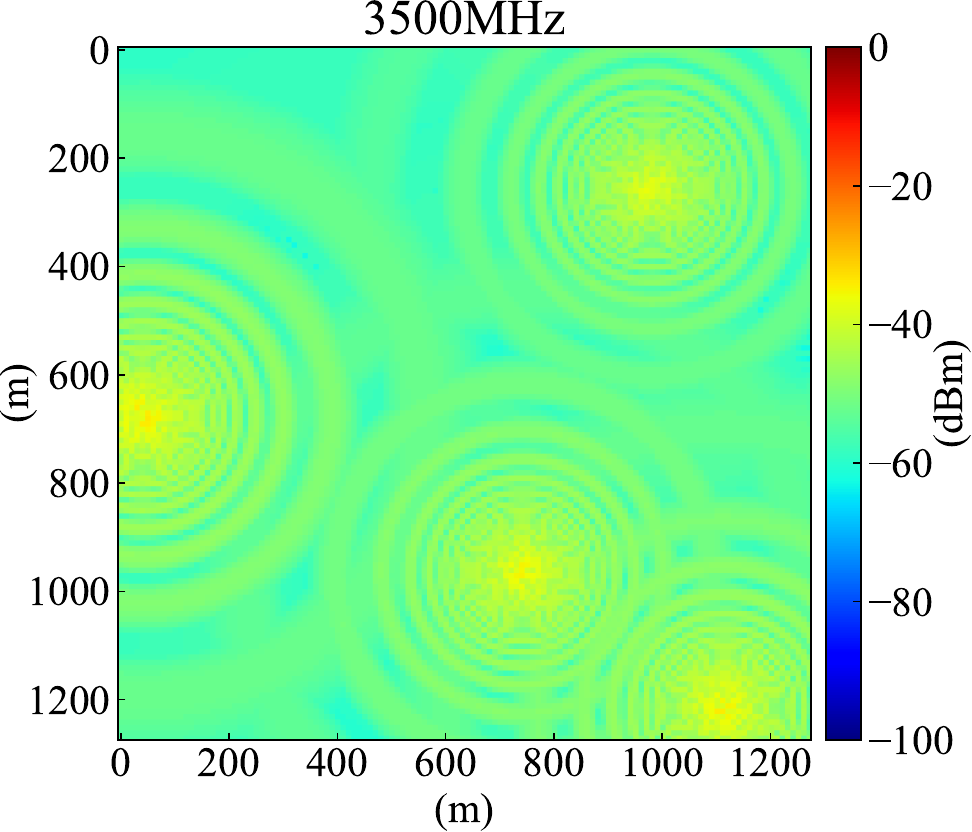}   
            \hfill
            \includegraphics[width=1.82in] {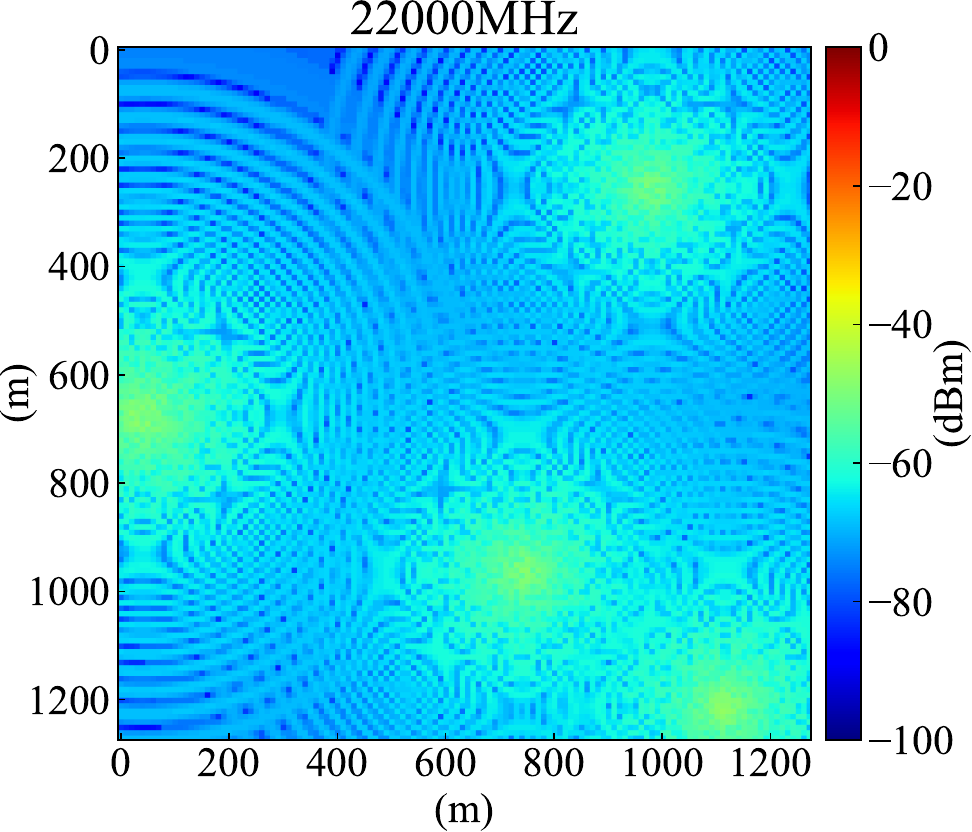} 
        \end{minipage}
        \label{sce1}
    }
    \vspace{2pt} % 调整行间距
    \centering
    \subfloat[A building map and radio maps of different frequency bands in a dense urban scenario.]{
        \begin{minipage}[c]{1\linewidth}
            \centering
            \includegraphics[width=1.525in] {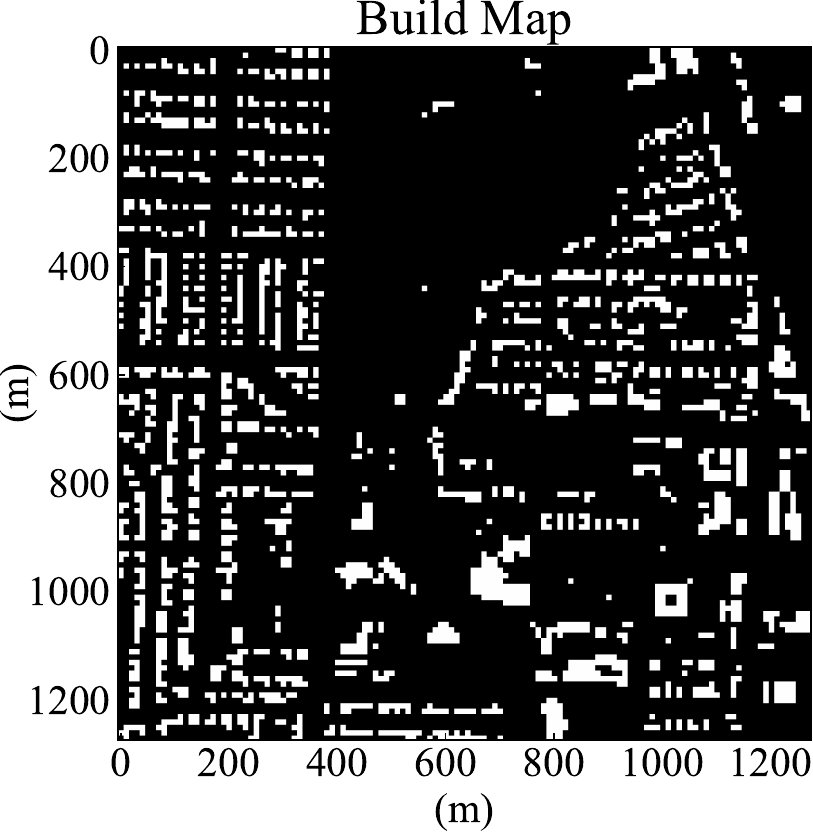} \hfill
            \includegraphics[width=1.82in] {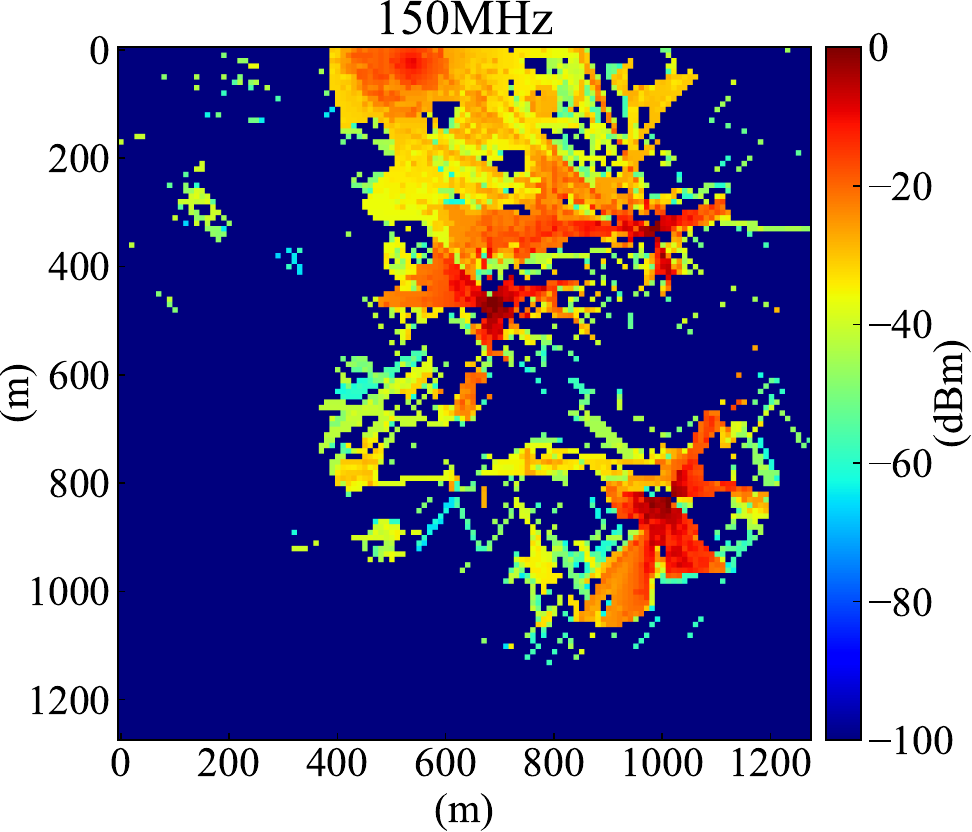} \hfill
            \includegraphics[width=1.82in] {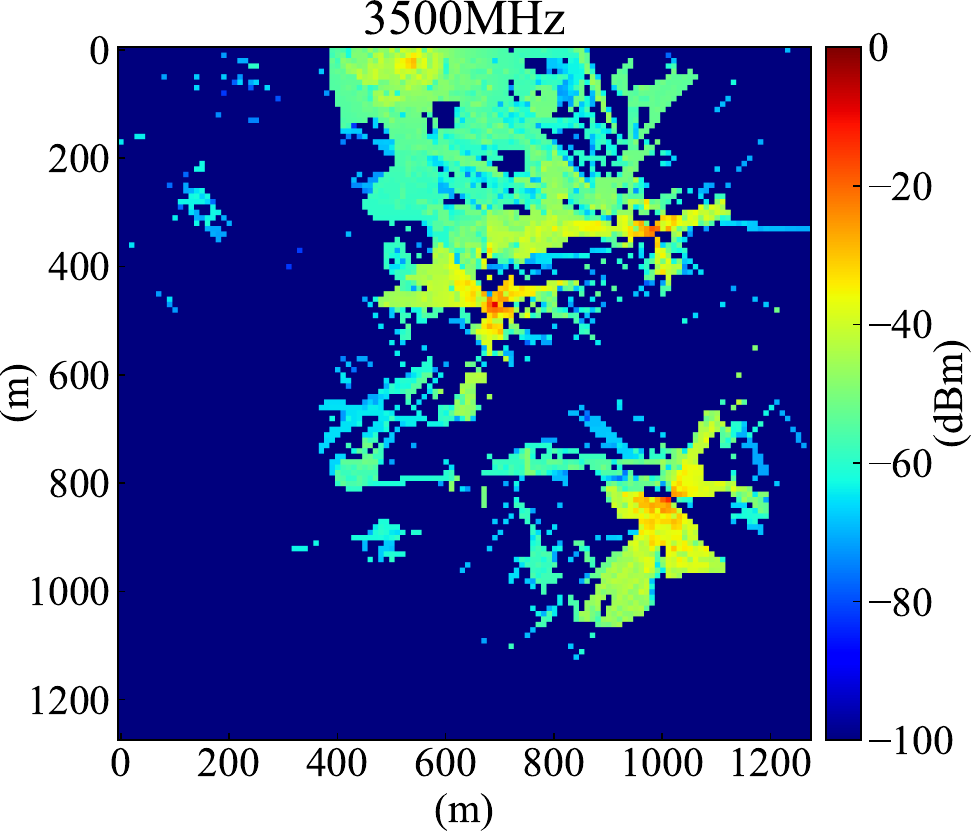}  
            \hfill
            \includegraphics[width=1.82in] {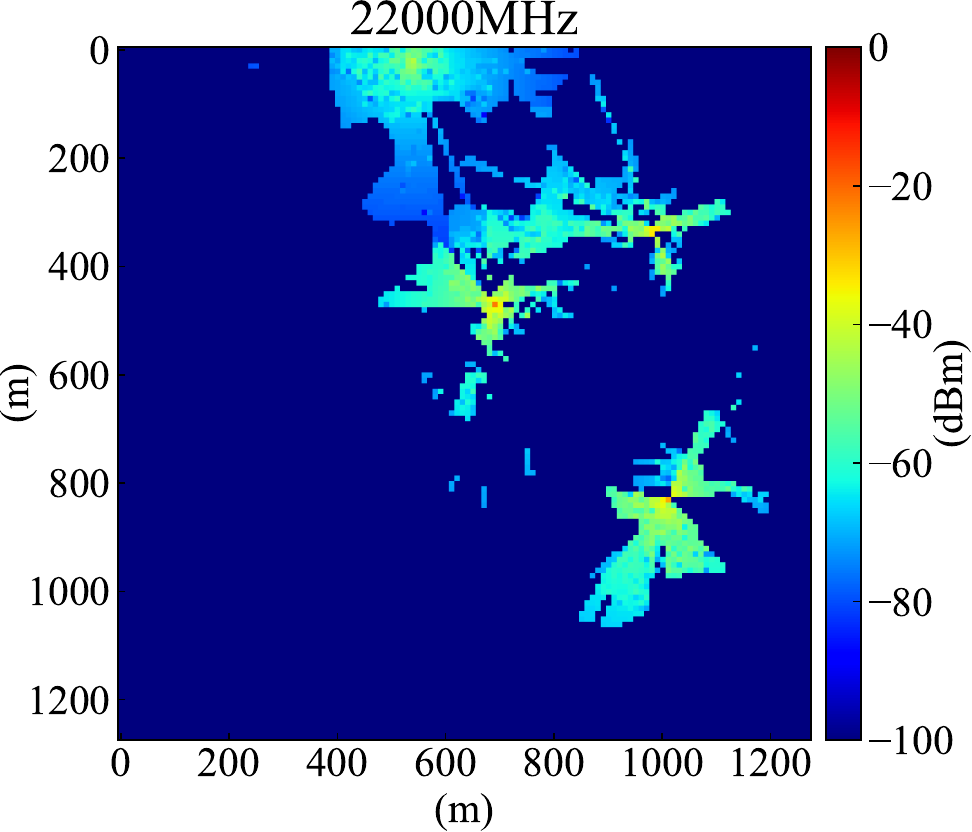} 
        \end{minipage}
        \label{sce2}
    } 
    \caption{Building maps and radio maps of the SpectrumNet dataset across different scenarios and frequencies. }
    \vspace{-2mm}
    \label{fig_spectrum}
\end{figure*}

Fig.~\ref{fig_spectrum} illustrates examples of two scenarios at different frequencies in the SpectrumNet. As depicted in Fig.~\ref{fig_spectrum}, different building layouts result in distinct propagation effects in various scenarios. We can observe that the radio map differs between the frequency bands of 150 MHz and 22 GHz.

\begin{table}[tb]
    \centering      % 居中显示  
    \caption{Properties of the SpectrumNet Dataset. }   %显示题注，并引用\label
    \vspace{-2mm}
    \begin{tabular}{c|p{5cm}}  % 第二列设置为8cm宽，可自动换行
    \toprule
        \textbf{Properties}   & \textbf{SpectrumNet}\\
        \hline
        Real world maps  &15300 \\
        Projection area of each map  &1.28km$\times$1.28km \\
        Spatial resolution &10m \\
        Scenario types & 11 \\
        Sample heights &1.5m, 30m, 200m \\
        Frequency bands &150MHz, 1.5GHz, 1.7GHz, 3.5GHz, 22GHz \\
        \bottomrule                                         
    \end{tabular}
    \label{tab_spectrum}
    \vspace{-2mm}
\end{table}

\subsection{Baselines and Metrics}
\subsubsection{Baselines}
We compare UniRM with a broad collection of state-of-the-art models for radio map construction. To ensure a comprehensive comparison, we investigate the proposed UniRM's performance in conjunction with interpolation and deep learning methods. 

\begin{itemize}
\item \textbf{GT} \cite{graphinterpolation}. For radio map construction, we consider the state-of-the-art interpolation-based method, Graph-Interpolation (GT). GT leverages graph signal interpolation techniques to estimate unmeasured radio signal values based on spatial correlations.

\item \textbf{RadioUNet} \cite{RadioUNet}. RadioUNet employs a symmetric encoder-decoder architecture that effectively captures contextual information, making it a representative and widely adopted deep learning-based solution.

\item \textbf{PMNet} \cite{PMNet}. PMNet is a scalable and generalizable framework for path loss prediction, which adopts an encoder-decoder architecture with atrous (dilated) convolutions to handle scale variations and capture the broader spatial context in radio map data.

\item \textbf{PEFNet} \cite{PEFNet}. PEFNet is a UNet-based method for radio map construction that jointly leverages expert knowledge and data-driven learning.

\item \textbf{UNetDCN}~\cite{UNetDCN}. UNetDCN is also a framework that employs UNet as its backbone. Based on the standard UNet, UNetDCN replaces some convolutional layers with detachable convolutional layers. This layer calculates the offset of sampling points through learnable parameters to flexibly expand the receptive field, facilitating the propagation of information in any direction.

\item \textbf{AE} \cite{AE}. AE is a radio map construction method based on deep autoencoders, which uses a fully convolutional deep completion autoencoder architecture to exploit the underlying manifold structure of radio maps.

\item \textbf{RME-GAN} \cite{RME-GAN}. RME-GAN employs a conditional generative adversarial network (cGAN) to generate radio maps by learning the distribution of radio signals conditioned on known measurements.
\end{itemize}

\begin{figure*}[t]
    \centering
    \vspace{-2mm}
    \subfloat[]{\includegraphics[width=1.7in]{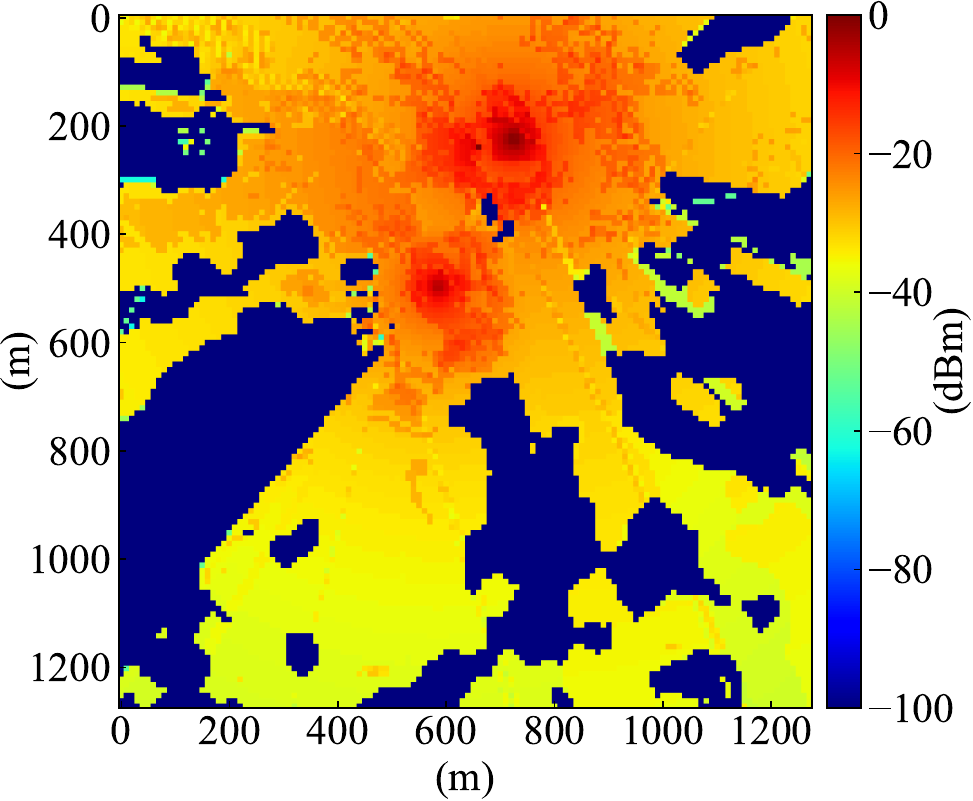}}\label{fig: overall_d}
    \subfloat[]{\includegraphics[width=1.7in]{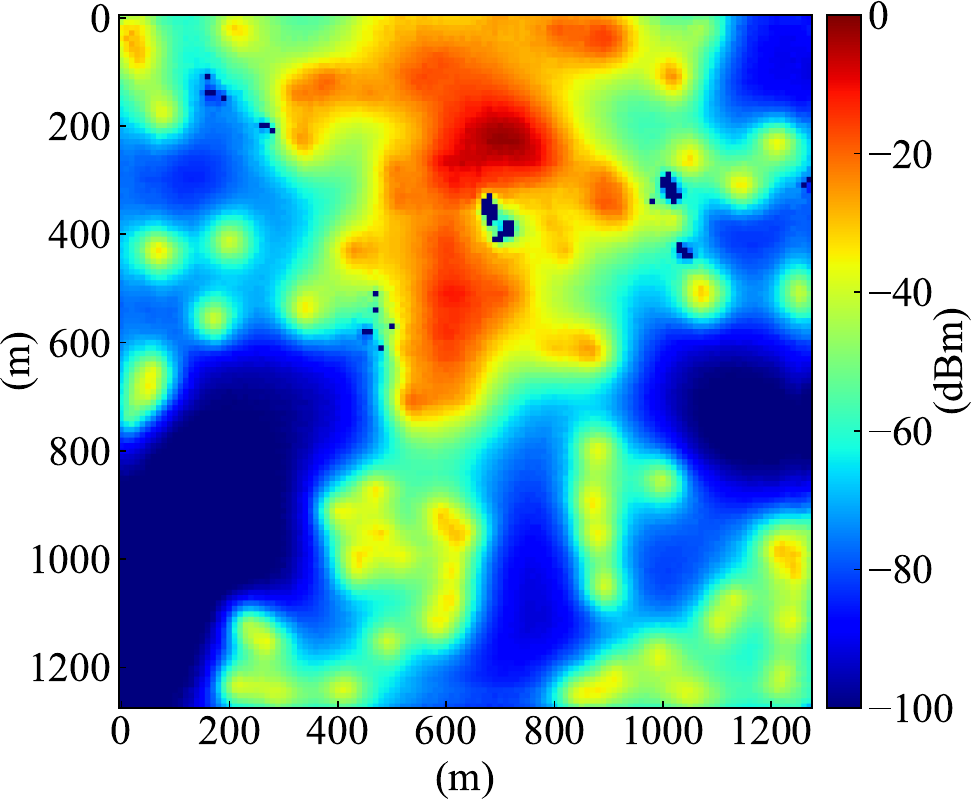}}\label{fig: overall_a}\hfil
    \subfloat[]{\includegraphics[width=1.7in]{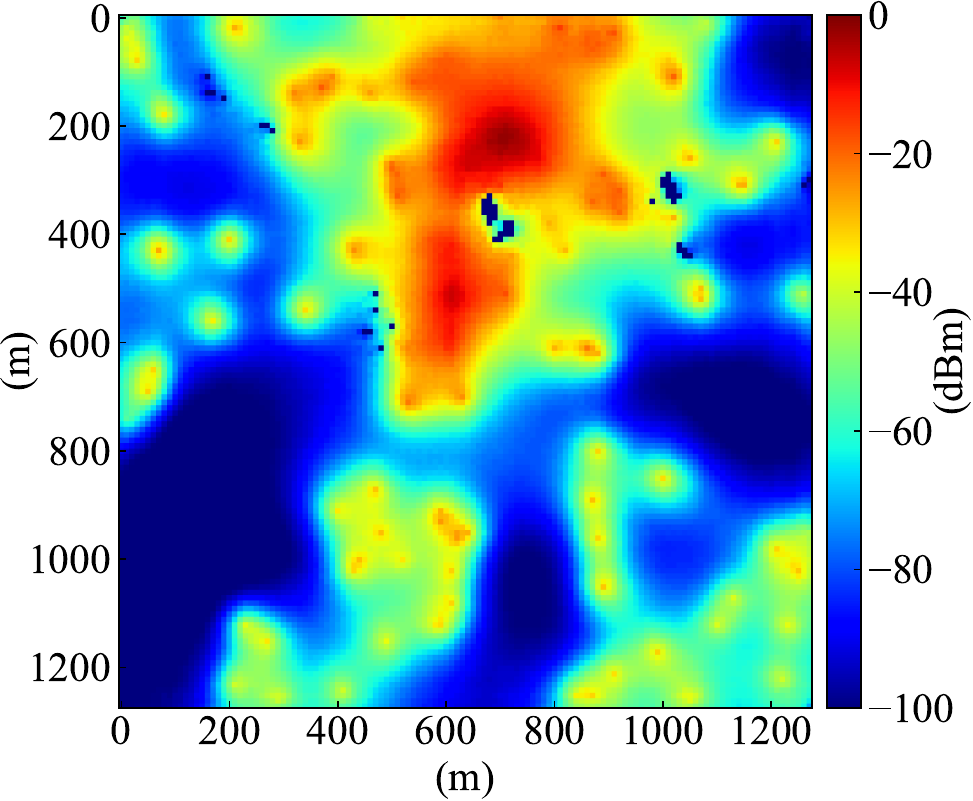}}\label{fig: overall_b}\hfil
    \subfloat[]{\includegraphics[width=1.7in]{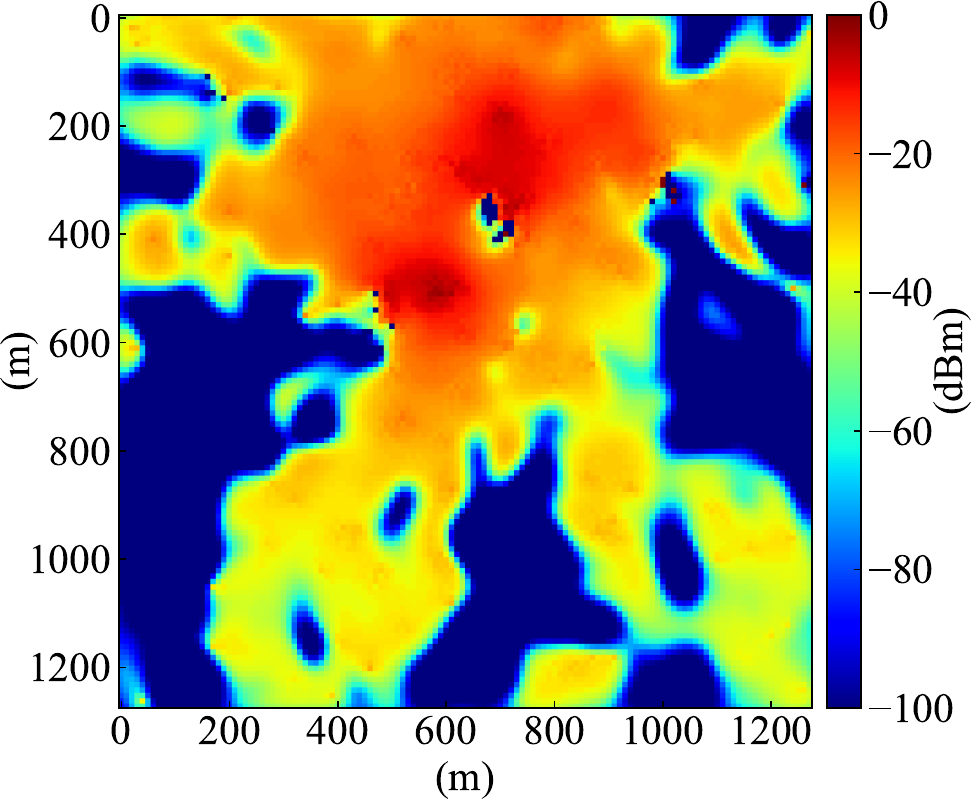}}\label{fig: overall_c}\hfil
    \caption{Visualization: constructed radio maps of the SpectrumNet dataset. (a) ground truth, (b) radio map constructed by RadioUNet, (c) radio map constructed by PEFNet, (d) radio map constructed by UniRM (Ours).}
    \vspace{-2mm}
    \label{fig_compare}
\end{figure*}

\subsubsection{Metrics}
We employ four metrics to evaluate the quality of radio map construction: the mean squared error (MSE), root mean squared error (RMSE), normalized mean squared error (NMSE), and peak signal-to-noise ratio (PSNR).

\begin{table}[tb]
    \centering      % 居中显示  
    \vspace{-3mm}
    \caption{Performance comparison of radio map construction. Metrics marked with $\downarrow$ indicate better performance with lower values, while those marked with $\uparrow$ indicate better performance with higher values. Bold denotes the best results, and \underline{underline} denotes the second-best results. }   %显示题注，并引用\label
    \renewcommand{\arraystretch}{1.2} % 设置行高为1.2倍
    \begin{tabular}{ccccc}
    \toprule
        \textbf{Methods}   & \textbf{MSE}\textdownarrow  &\textbf{NMSE}\textdownarrow &\textbf{RMSE}\textdownarrow &\textbf{PSNR}\textuparrow  \\
\cmidrule(lr){1-1} \cmidrule(lr){2-5}
        GT     &{454.280} 	&{0.0897}	&{20.85} 	&{18.973} \\
        RadioUNet     &{235.872} 	&\underline{0.0420}	&\underline{15.10} 	&{21.520} \\
        PMNet     &{251.748} 	&{0.0450}	&{15.66} 	&{21.240} \\
        PEFNet     &\underline{233.604} 	&\underline{0.0420}	&{15.12} 	&\underline{21.580} \\
        UNetDCN     &{233.928} 	&{0.0421}	&{15.12} 	&{21.560} \\
        RME-GAN     &{263.088} 	&{0.0470}	&{16.02} 	&{21.030} \\
        AE     &{296.784} 	&{0.0530}	&{17.10} 	&{20.500} \\
        UniRM     &\textbf{203.472} 	&\textbf{0.0378}	&\textbf{13.22} 	&\textbf{23.850} \\    

 \hline
         \textbf{Improv.}      &	\textbf{12.90\%} 	&	\textbf{10\%} 	&	\textbf{12.40\%} 	&	\textbf{10.5\%} 
 \\       
        \bottomrule
                                         
    \end{tabular}
    \vspace{-3mm}
    \label{tab_main_result}
\end{table}

MSE measures the average of the squares of the errors, i.e., the average squared difference between the estimated values $\hat{y}_i$ and the ground truth $y_i$. A lower MSE indicates that the predictions are closer to the reference values.
\begin{equation}
    \text{MSE} = \frac{1}{N}\sum_{i=0}^{N}(y_i - \hat{y}_i)^2,
\end{equation}
where $N$ is the number of data points, $y_i$ is the ground truth value, and $\hat{y}_i$ is the predicted value.

RMSE is the square root of MSE, providing an error metric in the same units as the original measurements. It reflects the magnitude of the prediction error and is widely used to evaluate model accuracy.
\begin{equation}
    \text{RMSE} =  \sqrt{\frac{1}{N}\sum_{i=0}^{N}(y_i - \hat{y}_i)^2}.
\end{equation}

NMSE normalizes the squared error by the signal power of the ground truth. It provides a relative error metric that is independent of the absolute scale of the measurements, facilitating fair comparison across different datasets or scenarios.
\begin{equation}
    \text{NMSE} = \frac{\sum_{i=0}^{N}(y_i - \hat{y}_i)^2}{\sum_{i=0}^{N}y_i^2}.
\end{equation}

PSNR is defined as the ratio between the maximum possible power of a signal and the power of interfering noise that affects the fidelity of its representation. PSNR is typically expressed in decibels (dB) and provides an approximate measure of the perceived quality of construction.
\begin{equation}
     \text{PSNR} = 10\log_{10}\left(\frac{r^2}{\text{MSE}}\right),
\end{equation}
where $r$ is the maximal possible signal value in the radio map.

\subsubsection{Implementation Details}
Sparse observations are sampled uniformly at random from each radio map for training and testing. We randomly select 163 sampling points from a radio map of size $128\times 128$, resulting in a sampling rate of $1\%$. The dataset is divided into training, validation, and testing sets in a 7:1:2 ratio. The training process consists of two phases, both utilizing an AdamW optimizer \cite{AdmW} with a cosine decaying \cite{consine_decays} learning rate, starting from $5\times 10^{-5}$ and reducing to $1 \times 10^{-6}$. In the pre-training stage, we train the backbone network of UniRM without any input of prompt information. In the prompt training stage, we introduce the prompt network and prompt information to guide the model in adapting to various data distributions.

\begin{table*}[tb]
\centering      % 居中显示
\vspace{-2mm}
\caption{Performance evaluation of radio map construction across various scenarios.}   %显示题注，并引用
\vspace{-2mm}

\resizebox{0.9\linewidth}{!}
{
\begin{tabular}{cccccccccccccccc}
\toprule  % 用来在表格的顶部绘制一条较粗的水平线

\multicolumn{1}{l}{\multirow{2}{*}{\textbf{Methods}}} &
\multicolumn{3}{c}{\textbf{Grassland}} &
\multicolumn{3}{c}{\textbf{Island}} &
\multicolumn{3}{c}{\textbf{Ocean}} &
\multicolumn{3}{c}{\textbf{Lake}} &
\\

 \cmidrule(lr){2-4} \cmidrule(lr){5-7} \cmidrule(lr){8-10} \cmidrule(lr){11-13} \cmidrule(lr){14-16} % 分段横线

 & \textbf{RMSE}\textdownarrow  & \textbf{NMSE}\textdownarrow  & \textbf{PSNR}\textuparrow    & \textbf{RMSE}\textdownarrow  & \textbf{NMSE}\textdownarrow  & \textbf{PSNR}\textuparrow   & \textbf{RMSE}\textdownarrow  & \textbf{NMSE}\textdownarrow  & \textbf{PSNR}\textuparrow   & \textbf{RMSE}\textdownarrow  & \textbf{NMSE}\textdownarrow  & \textbf{PSNR}\textuparrow   \\

\cmidrule(lr){1-1} \cmidrule(lr){2-4} \cmidrule(lr){5-7} \cmidrule(lr){8-10} \cmidrule(lr){11-13} 

GT	&19.188 &	0.0593	&	19.598	&	19.656 	&	0.0672	&	19.296	&	5.598 	&	0.0045	&	30.249	&	11.430 	&	0.0241	&	24.747			\\												
RadioUNet	&14.778	&	\underline{0.0346}	&\underline{22.02}	&\underline{14.400}	&\underline{0.0367}	&\underline{22.04}	&4.320	&	0.0027	&	32.3	&9.108 	&	0.0135	&	26.17		\\
PMNet	&	14.868 	&	0.0366	&	21.893	&	14.832 	&	0.0374	&	21.73	&	5.832 	&	0.0049	&	29.81	&	9.738 	&	0.0149	&	25.506			\\
PEFNet	&	\underline{14.562}	&	0.0336	&	21.921	&14.544   &	0.037	&	21.961	&\underline{4.140 }	&\underline{0.0024}	&\underline{32.79}	&	\underline{9.000 }	&\underline{0.013}	&\underline{26.262}		\\
UNetDCN	&	14.598 	&	0.0336	&	21.89	&	14.634 	&	0.0369	&	21.911	&	4.212 	&	0.0025	&	32.629	&	9.072  	&\underline{0.013}	&	26.144		\\
RME-GAN	&	15.480 	&	0.0376	&	21.337	&	15.444 	&	0.0405	&	21.371	&	6.336 	&	0.0057	&	29.097	&	10.260  	&	0.0165	&	25.015			\\
AE	&	16.128 	&	0.0416	&	21.021	&	15.894 	&	0.043	&	21.126	&	7.758 	&	0.0085	&	27.327	&	11.196  	&	0.0222	&	24.222	\\										
\textbf{UniRM}&	\textbf{13.680}	&	\textbf{0.0337}	&	\textbf{22.882}	&	\textbf{12.600}	&	\textbf{0.0332}	&	\textbf{24}	&	\textbf{3.420}	&	\textbf{0.0019}	&	\textbf{34.651}	&	\textbf{6.997}	&	\textbf{0.0122}	&	\textbf{30.199}\\
	
% \bottomrule   % 用来在表格的底部绘制一条较粗的水平线
\end{tabular}}

\resizebox{0.9\linewidth}{!}
{
\begin{tabular}{cccccccccccccccc}
\toprule  
\multicolumn{1}{l}{\multirow{2}{*}{\textbf{Methods}}} &
\multicolumn{3}{c}{\textbf{Dense urban}} &
\multicolumn{3}{c}{\textbf{Rural}} &
\multicolumn{3}{c}{\textbf{Ordinary urban}} &
\multicolumn{3}{c}{\textbf{Desert}}  \\

% \cline{2-16}
 \cmidrule(lr){2-4} \cmidrule(lr){5-7} \cmidrule(lr){8-10} \cmidrule(lr){11-13} \cmidrule(lr){14-16} % 

 & \textbf{RMSE}\textdownarrow  & \textbf{NMSE}\textdownarrow  & \textbf{PSNR}\textuparrow    & \textbf{RMSE}\textdownarrow  & \textbf{NMSE}\textdownarrow  & \textbf{PSNR}\textuparrow   & \textbf{RMSE}\textdownarrow  & \textbf{NMSE}\textdownarrow  & \textbf{PSNR}\textuparrow   & \textbf{RMSE}\textdownarrow  & \textbf{NMSE}\textdownarrow  & \textbf{PSNR}\textuparrow      \\

\cmidrule(lr){1-1} \cmidrule(lr){2-4} \cmidrule(lr){5-7} \cmidrule(lr){8-10} \cmidrule(lr){11-13} 

GT	&	24.318	&	0.135	&	17.413	&	23.436	&	0.0899	&	17.77	&	24.21	&	0.115	&	17.485	&	24.354	&	0.1091	&	17.42	\\										
RadioUNet	&	17.046	&	0.0657	&	20.54	&	17.064	&	0.0486	&	20.79	&	17.892	&	0.0525	&	20.137	&	20.376	&	0.06	&	18.96		\\
PMNet	&	17.712	&	0.0711	&	20.177	&	17.73	&	0.0517	&	20.181	&	17.226	&	0.0567	&	20.411	&	18.162	&	0.0621	&	19.995		\\
PEFNet	&	\underline{16.884}	&	\textbf{0.0643}	&	\underline{20.596}	&17.01	&	0.0487	&\underline{20.555}	&\underline{16.416}	&\underline{0.0515}	&\underline{20.826}	&17.838	&	0.0598	&	20.177	\\
UNetDCN	&16.956	&	\underline{0.0655}	&	20.565	&17.208	&	0.0495	&	20.448	&16.47	&\underline{0.0515}	&	20.803	&	\underline{17.766}	&	0.0594	&\underline{20.2}	\\
RME-GAN	&18.018	&	0.0732	&	20.015	&	\underline{16.74}	&	\textbf{0.0452}	&	20.72	&18.018	&	0.0732	&	20.015	&18.018	&	\underline{0.0542}	&	20.061	\\
AE	&	19.35	&	0.0842	&	19.408	&	19.044	&	0.0598	&	19.547	&	19.206	&	0.0707	&	19.472	&	19.296	&	0.0693	&	19.45		\\										
\textbf{UniRM}&	\textbf{16.38}	&	0.0678	&	\textbf{21.021}	&	\textbf{16.38}	&\underline{0.0465}	&	\textbf{21.02}	&	\textbf{15.75}	&	\textbf{0.0504}	&	\textbf{21.437}	&	\textbf{15.354}	&	\textbf{0.0471}	&	\textbf{21.73}	&	\\	
\bottomrule   % 用来在表格的底部绘制一条较粗的水平线
\end{tabular}}
\label{tab_scenario}
\vspace{-2mm}
\end{table*}

\begin{table*}[tb]
\centering      % 居中显示
\vspace{-2mm}
\caption{Performance evaluation of radio map construction in different frequency bands.}  
\vspace{-2mm}
\resizebox{0.9\linewidth}{!}
{
\begin{tabular}{cccccccccccccccc}
\toprule  % 用来在表格的顶部绘制一条较粗的水平线

\multicolumn{1}{l}{\multirow{2}{*}{\textbf{Methods}}} &
\multicolumn{3}{c}{\textbf{150MHz}} &
\multicolumn{3}{c}{\textbf{1.7GHz}} &
\multicolumn{3}{c}{\textbf{3.5GHz}} &
\multicolumn{3}{c}{\textbf{22GHz}} \\

% \cline{2-16}
 \cmidrule(lr){2-4} \cmidrule(lr){5-7} \cmidrule(lr){8-10} \cmidrule(lr){11-13} \cmidrule(lr){14-16} % 分段横线

 & \textbf{RMSE}\textdownarrow  & \textbf{NMSE}\textdownarrow  & \textbf{PSNR}\textuparrow    & \textbf{RMSE}\textdownarrow  & \textbf{NMSE}\textdownarrow  & \textbf{PSNR}\textuparrow   & \textbf{RMSE}\textdownarrow  & \textbf{NMSE}\textdownarrow  & \textbf{PSNR}\textuparrow   & \textbf{RMSE}\textdownarrow  & \textbf{NMSE}\textdownarrow  & \textbf{PSNR}\textuparrow     \\

\cmidrule(lr){1-1} \cmidrule(lr){2-4} \cmidrule(lr){5-7} \cmidrule(lr){8-10} \cmidrule(lr){11-13} 

GT	&26.035  	&0.0746 	&	16.846 	 	&20.877  	&	0.0757 	&	18.761 	&19.500  	&	0.0773 	&	19.355 	&17.461  	&	0.1325 	&	20.291 \\														RadioUNet	&18.828  	&\underline{0.0392} 	&	19.68	&15.138  	&	0.0400 	&	21.580	&	\underline{14.040} 	&	0.0410 	&\underline{22.26}	&12.042 	&	0.0626 	&	23.54	\\
PMNet	&19.494 &	0.0421 	&	19.374 	&15.606 	&	0.0425 	&21.293	&14.742 	&	0.0442 	&	21.776 	&12.384 	&	0.0658 	&	23.277 	\\
PEFNet	&18.810  	&	0.0393 	&	19.691 	&\underline{15.048} 	&	0.0400 	&\underline{21.625} 	&14.058  	&\underline{0.0406} 	&	22.226 	&11.952 	&	0.0617 	&\underline{23.724} 	\\
UNetDCN	&	\underline{18.792} 	&	0.0393 	&	\underline{19.706} 		&15.066  	&\underline{0.0399} 	&	21.62 	&14.058  	&\underline{0.0406} 	&	22.218 	&\underline{11.790} 	&\underline{0.0601} 	&	23.594 	\\

RME-GAN	&19.934 &	0.0440 	&	19.183 	 	&16.012  	&	0.0451 	&	21.085 	&15.005  	&	0.0458 	&	21.622 	&12.662  	&	0.0689 	&	23.082 	\\
AE	&21.174 	&	0.0494 	&	18.642 	&16.995  	&	0.0504 	&	20.555 	&15.899  	&	0.0515 	&	21.122 	&13.500  	&	0.0780 	&	22.517 	\\
									
\textbf{UniRM}&	\textbf{17.269} 	&	\textbf{0.0361} 	&	\textbf{20.815} 		&	\textbf{13.869} 	&	\textbf{0.0367} 	&	\textbf{22.632} 	&	\textbf{12.944} 	&	\textbf{0.0375} 	&	\textbf{23.206} 	&	\textbf{10.674} 	&	\textbf{0.0545} 	&	\textbf{24.707} 	\\	
\bottomrule   % 用来在表格的底部绘制一条较粗的水平线
\end{tabular}}
\vspace{-2mm}
\label{tab_freq}
\end{table*}

\subsection{Overall Performance Evaluation}
Table~\ref{tab_main_result} presents the overall performance comparison of different methods on the dataset. The results show that the GT performs the worst across most evaluation metrics, significantly underperforming compared to all other methods. Our proposed UniRM achieves the best results across all four metrics, i.e., MSE, RMSE, NMSE, and PSNR, with significant improvements over existing methods. Notably, UniRM attains the highest PSNR, indicating that the generated radio maps preserve sharper structural edges and more faithful signal distributions than all baselines. These results validate UniRM as a universal large model with superior accuracy for constructing 3D radio maps.

To further evaluate the quality of radio map construction, we provide a visual comparison among RadioUNet, PEFNet, and our proposed UniRM in a dense urban scenario from the SpectrumNet dataset, as illustrated in Fig.~\ref{fig_compare}. Compared to RadioUNet and PEFNet, UniRM exhibits significant visual improvements, achieving sharper and more precise boundary delineation that accurately reflects the shadowing effects of urban structures. The estimated radio map generated by UniRM aligns more closely with the ground truth, successfully capturing subtle spatial variations in path loss intensity. These visual results highlight UniRM’s superior capability to extract fine-grained radio propagation patterns under complex environmental conditions, which is consistent with the quantitative improvements reported in Table~\ref{tab_main_result}.

\subsection{Radio Map Construction Across Various Scenarios}
We evaluate the performance of radio map construction across various scenarios. For baselines, we train dedicated models for each scenario, since they are not inherently designed to generalize across multiple environments, while UniRM is evaluated across all scenarios. As shown in Table~\ref{tab_scenario}, we compare the proposed UniRM with baselines in eight scenarios. The performance varies significantly across various scenarios. Radio maps of ocean scenarios achieve the best performance among the ten scenarios. Scenarios with complex buildings, such as dense urban and suburban, yield lower performance. Among all the methods, UniRM outperforms the others in most cases, highlighting its superiority in universal capabilities across scenarios.

\subsection{Multi-band Radio Map Construction}
We evaluate radio map construction across four distinct frequency bands. Each baseline is trained separately for every frequency band, ensuring a fair comparison with UniRM. Table~\ref{tab_freq} presents the performance results for four distinct frequency bands. The results vary across metrics. While NMSE tends to be lower at lower frequencies, both RMSE and PSNR indicate that construction accuracy is actually better at higher frequencies (e.g., 22 GHz). This discrepancy arises from the physical nature of propagation: low-frequency signals with longer wavelengths undergo stronger diffraction and multipath, which complicates the environment and reduces construction accuracy. In contrast, high-frequency signals exhibit more line-of-sight characteristics, leading to clearer propagation patterns. Despite these variations, UniRM consistently performs best in all frequency bands.

\subsection{Multi-height Radio Map Construction}
We evaluate radio map construction at different receiver heights. For a fair comparison, baselines are trained individually for each height, while UniRM is evaluated across all heights. Table~\ref{tab_height} shows the performance of radio map construction at three distinct heights. The aerial network at 200m achieves the best performance, while the terrestrial network at 1.5m performs the worst. This disparity is attributed to the greater reflection, diffraction, and shadowing effects from buildings on the terrestrial network, making it more challenging to construct a radio map than the aerial network. Our proposed UniRM achieves the best performance across all heights.

\begin{table*}[tb]
\vspace{-2mm}
\centering      
\caption{Performance evaluation of radio map construction in different heights.}   %显示题注，并引用\label
\vspace{-2mm}
\renewcommand{\arraystretch}{1.2} % 设置行高为1.2倍
\resizebox{0.72\linewidth}{!}
{
\begin{tabular}{cccccccccc}
\toprule  % 用来在表格的顶部绘制一条较粗的水平线

\multicolumn{1}{l}{\multirow{2}{*}{\textbf{Methods}}} &
\multicolumn{3}{c}{\textbf{1.5m}} &
\multicolumn{3}{c}{\textbf{30m}} &
\multicolumn{3}{c}{\textbf{200m}} \\

% \cline{2-16}
 \cmidrule(lr){2-4} \cmidrule(lr){5-7} \cmidrule(lr){8-10} 

 &\textbf{RMSE}\textdownarrow  & \textbf{NMSE}\textdownarrow  &\textbf{PSNR}\textuparrow   &\textbf{RMSE}\textdownarrow  & \textbf{NMSE}\textdownarrow  &\textbf{PSNR}\textuparrow  &\textbf{RMSE}\textdownarrow  & \textbf{NMSE}\textdownarrow  &\textbf{PSNR}\textuparrow   \\

\cmidrule(lr){1-1} \cmidrule(lr){2-4} \cmidrule(lr){5-7} \cmidrule(lr){8-10} 

GT	&31.717  	&	0.2627 	&	15.151 	&15.854 	&	0.0438 	&	21.476 	&7.653  	&	0.0099 	&	27.778 	\\							
RadioUNet	&23.040 	&\underline{0.1307} 	&	17.900 	&11.916 &	0.0226 	&	23.666 	&5.742 	&	0.0053 	&	30.080 	\\
PMNet	&23.418 	&	0.1362 	&	17.734 &	12.366 &	0.0244 	&	 23.322	&6.696  	&	0.0070 	&	28.678 	\\
PEFNet	&\underline{22.896 }	&\textbf{0.1295} 	&\underline{17.933}	&11.826 	&	0.0224 	&23.716	&\underline{5.562 }	&\underline{0.0050} 	&\underline{30.367}	\\
UNetDCN	&22.974  	&	0.1310 	&	17.907 	&\underline{11.698} 	&\underline{0.0219} 	&\underline{23.812} 	&5.591  	&\underline{0.0050} 	&	30.307 	\\
RME-GAN	&23.775 	&	0.1395 	&	17.605 	&12.961  	&	0.0268 	&	22.899 	&7.265 	&	0.0082 	&	27.938 	\\
AE	&24.944  	&	0.1545 	&	17.184 	&13.797  &	0.0303 	&	22.362 	&8.486  	&	0.0112 	&	26.568 	\\
									
\textbf{UniRM}&	\textbf{20.844} 	&0.1318 	&	\textbf{19.352} 	&	\textbf{9.364} 	&	\textbf{0.0217} 	&	\textbf{27.094} 	&\textbf{4.623}  &	\textbf{0.0038} &	\textbf{32.266} 	\\
	
\bottomrule   % 用来在表格的底部绘制一条较粗的水平线
\end{tabular}}
\vspace{-2mm}
\label{tab_height}
\end{table*}

\subsection{Ablation Study}
\begin{figure}[tb]
    \centering
    \vspace{-2mm}
    \subfloat[]{\includegraphics[width=0.33\linewidth]{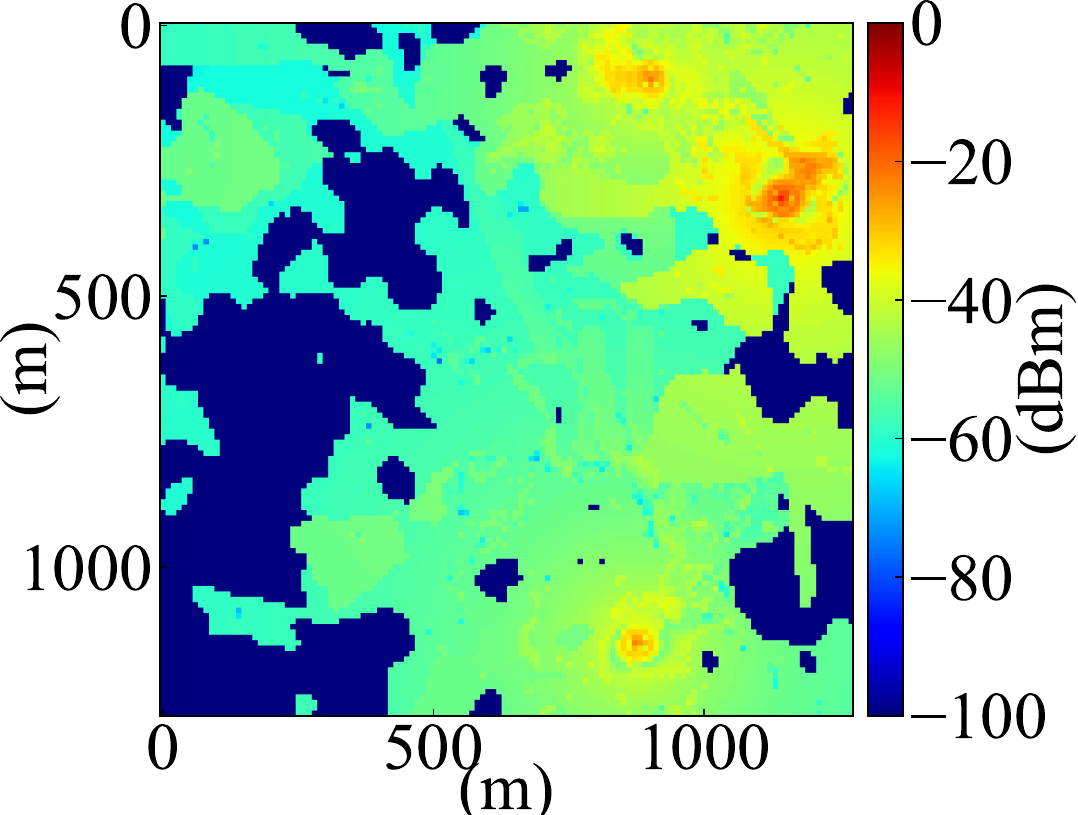} \label{fig_no_prompt}} 
    \subfloat[]{\includegraphics[width=0.33\linewidth]{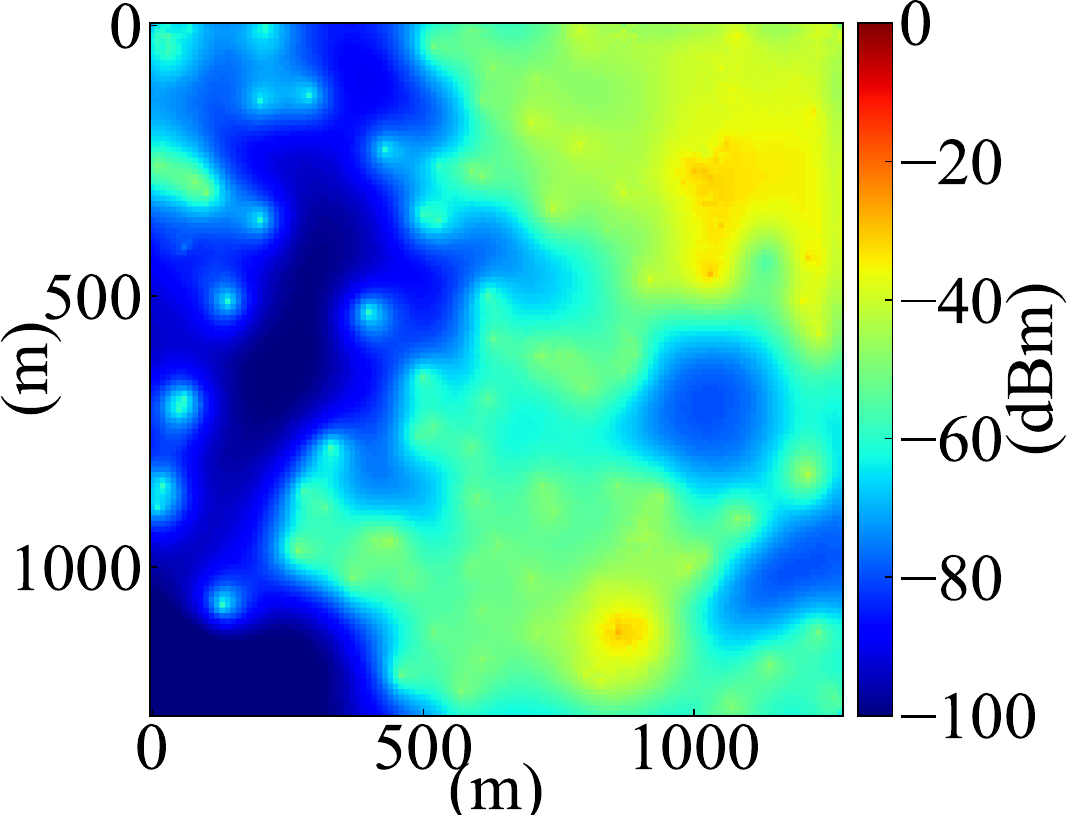}\label{fig_groundtruth}} 
    \subfloat[]{\includegraphics[width=0.33\linewidth]{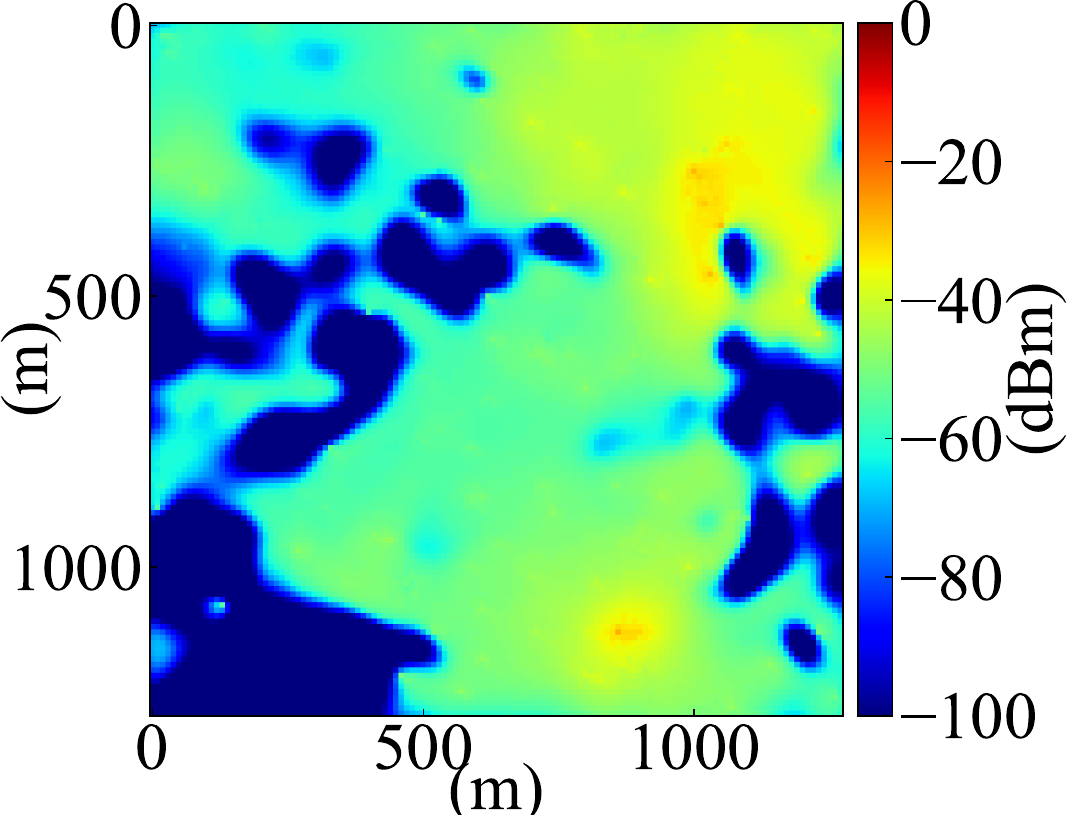}\label{fig_f_h_b}} 
    \vspace{-2mm}
    \caption{Visual comparison of generated radio maps using different UniRM variants.  (a) ground truth, (b) radio map constructed by UniRM w/o prompt, (c) radio map constructed by UniRM w/ prompt.}
    \vspace{-2mm}
    \label{fig_spec}
\end{figure}

Prompts serve as a crucial component in the UniRM model. We next investigate how the designed prompt network contributes to the overall performance. To specify, we use `bd' to denote building density, `f' for frequency, and `h' for height. Our analysis compares the complete design, featuring the prompt network with all three properties, against four degraded versions that individually remove `bd', `f', and `h', and a version without the entire prompt network. Table~\ref{tab_ablation_result} shows the overall results; as one can observe, removing any property decreases performance. By introducing the prompt network, our proposed UniRM model exhibits a superior performance in radio map construction. Fig.~\ref{fig_spec} presents the qualitative results to illustrate the visual disparity between radio maps generated with and without the prompt network. The qualitative results demonstrate that the prompt network enhances the model's ability to recover edges of the radio map that are obscured by environmental obstacles or propagation attenuation. 

\begin{table}[tb]
    \centering      % 居中显示  
    \vspace{-2mm}
    \caption{Ablation Study About Prompt Network.  We use `bd', `f', and `h' to denote building density, frequency, and height prompts, respectively. }   %显示题注，并引用\label
    \vspace{-2mm}
    \begin{tabular}{cccccc}
    \toprule
        \textbf{Methods}   & \textbf{MSE}\textdownarrow  &\textbf{NMSE}\textdownarrow &\textbf{RMSE}\textdownarrow  &\textbf{PSNR}\textuparrow  \\
        \cmidrule(lr){1-1} \cmidrule(lr){2-5}
        UniRM w/o Prompt     &218.376  	&	0.0410 	&14.44  	&	22.169 	\\        
        UniRM w/o `bd'     &	\underline{204.120} 	&	\underline{0.0393} 	&13.28 	&	\underline{23.790} 	\\      
        UniRM w/o `f'     &	206.028  	&	0.0395 	&13.32 	&	23.794 	\\       
        UniRM w/o `h'      &205.092   &0.0394   &\underline{13.27}  &23.779   \\
        \textbf{UniRM}    &	\textbf{203.472} 	&\textbf{0.0378} 	&\textbf{13.22} 	&\textbf{23.850} 	\\
        \bottomrule                                         
    \end{tabular}
    \vspace{-2mm}
    \label{tab_ablation_result}
\end{table}

\subsection{Generalization Ability Analysis}
We evaluate the zero-shot generalization capability of UniRM across diverse scenarios, frequency bands, and heights. We compare our method with three competitive baselines, RadioUNet, PEFNet, and RME-GAN, for comparison. 

\textbf{Cross-Scenario Generalization}. 
To assess cross-scenario generalization, we train UniRM on six scenarios from SpectrumNet and evaluate them on four unseen environments (island, lake, ordinary urban, and mountainous). Table~\ref{tab_genrl_scen} presents the generalization performance across various scenarios. The proposed UniRM achieves state-of-the-art performance across all unseen test scenarios, demonstrating robust cross-environment generalization. 

\begin{table*}[tb]
\centering      % 居中显示
\vspace{-3mm}
\caption{Zero-shot generalization performance across different scenarios.}   
\vspace{-3mm}
\footnotesize
\resizebox{0.9\linewidth}{!}
{
\begin{tabular}{cccccccccccccccc}
\toprule  % 用来在表格的顶部绘制一条较粗的水平线
\multicolumn{1}{l}{\multirow{2}{*}{\textbf{Methods}}} &
\multicolumn{3}{c}{\textbf{Island}} &
\multicolumn{3}{c}{\textbf{Lake}} &
\multicolumn{3}{c}{\textbf{Ordinary urban}} &
\multicolumn{3}{c}{\textbf{Mountainous}} \\
% \cline{2-16}
 \cmidrule(lr){2-4} \cmidrule(lr){5-7} \cmidrule(lr){8-10} \cmidrule(lr){11-13} \cmidrule(lr){14-16} 
 & \textbf{RMSE}\textdownarrow  & \textbf{NMSE}\textdownarrow  & \textbf{PSNR}\textuparrow    & \textbf{RMSE}\textdownarrow  & \textbf{NMSE}\textdownarrow  & \textbf{PSNR}\textuparrow   & \textbf{RMSE}\textdownarrow  & \textbf{NMSE}\textdownarrow  & \textbf{PSNR}\textuparrow   & \textbf{RMSE}\textdownarrow  & \textbf{NMSE}\textdownarrow  & \textbf{PSNR}\textuparrow     \\

\cmidrule(lr){1-1} \cmidrule(lr){2-4} \cmidrule(lr){5-7} \cmidrule(lr){8-10} \cmidrule(lr){11-13} 
										
RadioUNet	&\underline{16.092} 	&\underline{0.0441} 	&\underline{21.037} 	&\underline{10.836} 	&\underline{0.0185} 	&\underline{24.521} 	&19.445 	&	0.0726 	&	19.370 	&\underline{21.416} 	&\underline{0.0905} 	&\underline{18.502} 	\\
PEFNet	&16.568  	&	0.0470 	&	20.750 	&11.210 	&	0.0199 	&	24.253 		&\underline{19.386} 	&\underline{0.0717} 	&\underline{19.393} 	&21.907 	&	0.0959 	&	18.363 	\\
RME-GAN	&17.485  	&	0.0525 	&	20.323 	&11.962  	&	0.0222 	&	23.633 	&20.989  	&	0.0138 	&	18.716 	&23.351  	&	0.1065 	&	17.762 	\\									
\textbf{UniRM}&	\textbf{13.377} 	&	\textbf{0.0366} 	&	\textbf{23.550} 	&	\textbf{7.398} 	&\textbf{0.0133} 	&\textbf{29.627} 	 	&\textbf{17.755} 	&\textbf{0.0682} 	&\textbf{20.391} 	&\textbf{19.287} 	&	\textbf{0.0796} 	&\textbf{19.649} 	\\	
\bottomrule   % 用来在表格的底部绘制一条较粗的水平线
\end{tabular}}
\vspace{-3mm}
\label{tab_genrl_scen}
\end{table*}

\textbf{Multi-Band Generalization}. 
For cross-frequency generalization, we train UniRM on three low-frequency bands and test it on two unseen higher-frequency bands, i.e., 3.5 GHz and 22 GHz. Table~\ref{tab_genrl_freq} shows that UniRM maintains robust performance even on unseen frequency bands, outperforming existing methods.

\begin{table}[tb]
\centering     
\caption{Zero-shot generalization performance across different frequency bands.}   %显示题注，并引用\label
\vspace{-3mm}
\resizebox{0.9\linewidth}{!}
{
\begin{tabular}{cccccccccccccccc}
\toprule  % 用来在表格的顶部绘制一条较粗的水平线

\multicolumn{1}{l}{\multirow{2}{*}{\textbf{Methods}}} &
\multicolumn{3}{c}{\textbf{3.5GHz}} &
\multicolumn{3}{c}{\textbf{33GHz}} 
 \\
 \cmidrule(lr){2-4} \cmidrule(lr){5-7} 

 & \textbf{RMSE}\textdownarrow  & \textbf{NMSE}\textdownarrow  & \textbf{PSNR}\textuparrow    & \textbf{RMSE}\textdownarrow  & \textbf{NMSE}\textdownarrow  & \textbf{PSNR}\textuparrow    \\

\cmidrule(lr){1-1} \cmidrule(lr){2-4} \cmidrule(lr){5-7} 
RadioUNet	&\underline{15.232} 	&	0.0474 	&	21.504 	&14.650 &	0.0920 	&	21.805 	\\
PEFNet	&15.719  	&	0.0504 	&	21.227 	&15.037  	&	0.0964 	&	21.575 	\\
RME-GAN	&15.142  	&\underline{0.0470} 	&\underline{21.562} 	&\underline{13.695} 	&\underline{0.0804} 	&\underline{22.397} 	\\							
\textbf{UniRM}&	\textbf{13.794} 	&	\textbf{0.0432} 	&\textbf{22.721} 	&\textbf{11.841} 	&\textbf{0.0679} 	&\textbf{23.842} 	\\
\bottomrule   % 用来在表格的底部绘制一条较粗的水平线
\end{tabular}}
\vspace{-3mm}
\label{tab_genrl_freq}
\end{table}

\textbf{Height Generalization}. 
To evaluate the generalization of UniRM across different heights, we train UniRM at low heights, specifically 1.5m and 30m, and assess its generalization performance at 200m. As depicted in Table~\ref{tab_genrl_height}, UniRM significantly surpasses baselines in high-altitude radio map construction, confirming its strong generalization across varying heights.

The abovementioned experiments validate our knowledge network's ability to extract highly generalizable features and the memory network's capacity to generate optimal prompts for varying conditions. The reason behind this is that by integrating a pre-training and prompt learning framework, UniRM can address the issue of data distribution deviation in various scenarios, frequency bands, and heights.

\begin{table}[tb]
\centering      % 居中显示
\caption{Zero-shot generalization performance at height 200 m.}   
\vspace{-3mm}
% \renewcommand{\arraystretch}{1.2} % 设置行高为1.2倍
% \resizebox{0.9\linewidth}{!}
{
% \begin{tabular}{cccccccccccccccc}
\begin{tabular}{cccccccccccccccc}
\toprule  % 用来在表格的顶部绘制一条较粗的水平线
\footnotesize
% \multicolumn{1}{l}{\multirow{2}{*}{\textbf{Methods}}} &
% \multicolumn{3}{c}{\textbf{3.5GHz}} 
%  \\
    \textbf{Methods}   & \textbf{RMSE}\textdownarrow  & \textbf{NMSE}\textdownarrow  & \textbf{PSNR}\textuparrow    \\
\cmidrule(lr){1-1} \cmidrule(lr){2-4}
RadioUNet	&\underline{13.715} 	&\underline{0.0226} 	&\underline{23.647} 	\\
PEFNet	&13.805  	&	0.0303 	&	22.353 	\\
RME-GAN	&19.111  	&	0.0574 	&	19.497 	\\								
\textbf{UniRM} &	\textbf{9.963} 	&	\textbf{0.0208} 	&	\textbf{26.577} 	\\

\bottomrule   % 用来在表格的底部绘制一条较粗的水平线
\end{tabular}}
\label{tab_genrl_height}
\vspace{-3mm}
\end{table}

\begin{figure}[tb]
    \centering
    \vspace{-2mm}
 \includegraphics[width=0.6\linewidth]{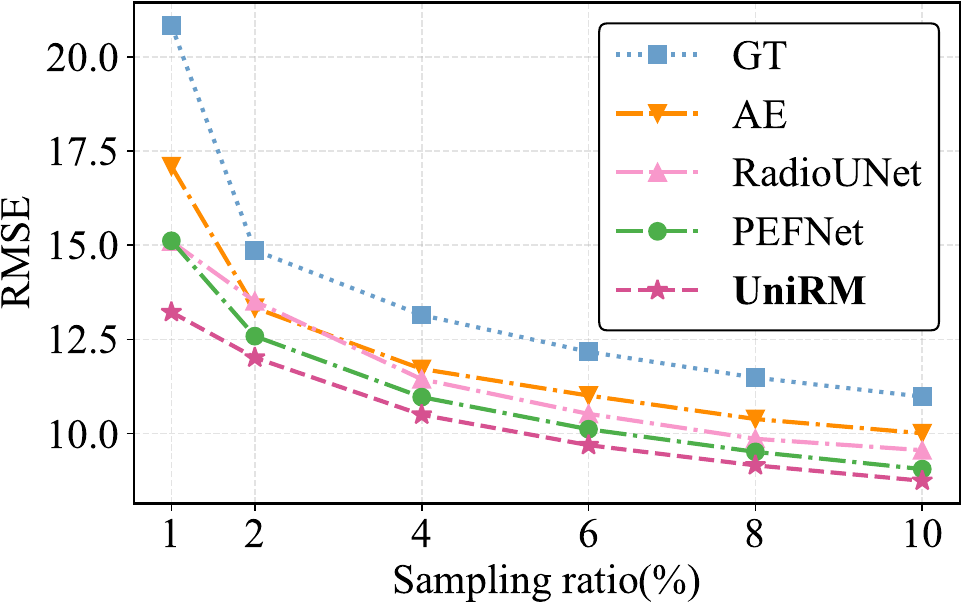}
 \vspace{-2mm}
    \caption{Performance analysis over different sampling ratios.}
    \vspace{-2mm}
    \label{fig_spr_ratio}
\end{figure}

\begin{figure}[tb]
    \centering
    \vspace{-2mm}
 \includegraphics[width=0.8\linewidth]{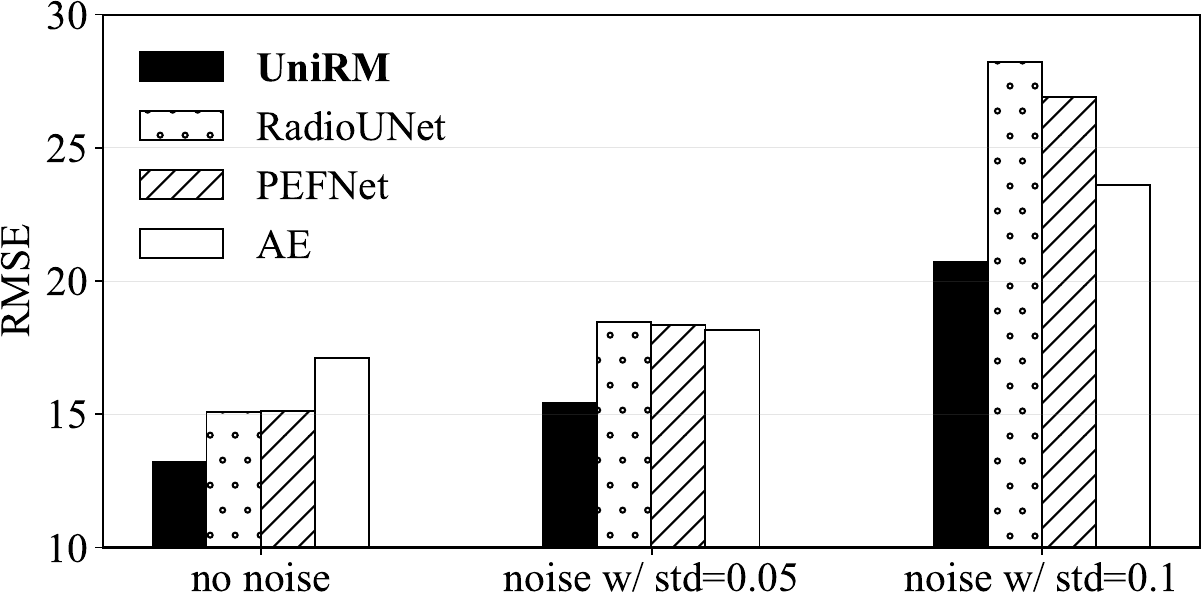}
 \vspace{-2mm}
    \caption{Performance analysis under noisy conditions. `std' denotes standard deviation.}
    \vspace{-2mm}
    \label{fig_noisie_bar}
\end{figure}

\subsection{Robustness Analysis}
To assess the practical applicability of UniRM, we conduct robustness analyses under various realistic conditions, including varying sampling ratios, noisy environments, and different region sizes. These analyses provide insights into the model's scalability and reliability in practical deployment scenarios.

\textbf{Performance at Different Sampling Ratios}. Fig.~\ref{fig_spr_ratio} shows the effect of sampling ratio on performance. As expected, all methods benefit from more measurements, with RMSE decreasing as the sampling ratio increases. Notably, UniRM consistently outperforms all baselines across the entire range. Even at the lowest ratio of 1\%, UniRM achieves significantly better accuracy, demonstrating its ability to exploit sparse observations effectively. The performance advantage persists at higher sampling densities, confirming the model's scalability and robustness under varying measurement conditions.

\textbf{Performance under Noise Conditions}.
To evaluate the practical robustness of radio map construction models in real-world scenarios, where measurement data are often corrupted by noise due to hardware limitations or environmental factors, we add Gaussian noise with standard deviations of 0.05 and 0.1 to the input measurements. Results in Fig.~\ref{fig_noisie_bar} show that performance degrades for all methods as noise increases. However, UniRM maintains the most stable performance, while baselines such as RadioUNet, PEFNet, and AE exhibit sharper declines at higher noise levels. These results highlight UniRM's superior noise robustness and practical reliability in real-world environments.

\textbf{Performance on Different Region Sizes}. 
UniRM trained on SpectrumNet using 1.28 km $\times$ 1.28 km radio maps. In real-world scenarios, requirements may vary depending on the area size. To assess the robustness of UniRM to varying region sizes, we evaluate the model, trained on 1.28 km $\times$ 1.28 km radio maps, on smaller regions (1 km $\times$ 1 km). We crop the original radio maps to the new size and pad them to match the model’s input dimension (128$\times$128). As shown in Table~\ref{tab_region_size}, although performance decreases on the 1 km $\times$ 1 km regions, UniRM still achieves satisfactory results, demonstrating its robustness and adaptability to varying region sizes.

\begin{table}[tb]
    \centering      % 居中显示  
    \vspace{-2mm}
    \caption{Performance on regions of varying sizes with UniRM trained on 1.28 km$\times$1.28 km radio maps. }   %显示题注，并引用\label
    \vspace{-2mm}
    \begin{tabular}{cccccc}
    \toprule
        \textbf{Region Sizes}   & \textbf{MSE}\textdownarrow  &\textbf{NMSE}\textdownarrow &\textbf{RMSE}\textdownarrow  &\textbf{PSNR}\textuparrow  \\
        \cmidrule(lr){1-1} \cmidrule(lr){2-5}
        {1.28 km$\times$1.28 km}    &	{203.472} 	&{0.0378} 	&{13.22} 	&{23.850} 	\\
        {1km$\times$1km}    &	{251.100} 	&{0.0696} 	&{15.59} 	&{21.400} 	\\
        \bottomrule                                         
    \end{tabular}
    \vspace{-2mm}
    \label{tab_region_size}
\end{table}

\begin{table}[tb]
\centering      % 居中显示
\caption{Parameter Count Analysis of Different Models. ‘M’ and ‘B’ denote parameter units in millions and billions, respectively. }   
\vspace{-3mm}
% \renewcommand{\arraystretch}{1.2} % 设置行高为1.2倍
% \resizebox{0.9\linewidth}{!}
{
% \begin{tabular}{cccccccccccccccc}
\begin{tabular}{c|c}
\toprule  % 用来在表格的顶部绘制一条较粗的水平线
\footnotesize
% \multicolumn{1}{l}{\multirow{2}{*}{\textbf{Methods}}} &
% \multicolumn{3}{c}{\textbf{3.5GHz}} 
%  \\
    \textbf{Methods}   & \textbf{Parameter Count}\\
    \hline
{GT}	&{--}		\\
{RadioUNet}	&{10.9 M}		\\
{PMNet}	&{33.4 M}		\\
{PEFNet}	&{13.3 M}		\\
{UNetDCN}	&{69.8 M}		\\
{AE}	&{4.3 M}		\\
{RME-GAN}	&{5.9 M}		\\
\hline
{LDM}	&{0.49B}		\\
{DiffusionSAT}	&{0.86B}		\\
{SpectralGPT}	&{0.63B}		\\
\hline
\textbf{UniRM}	&\textbf{0.69 B}		\\
\bottomrule   % 用来在表格的底部绘制一条较粗的水平线
\end{tabular}}
\label{tab_para_count}
\vspace{-3mm}
\end{table}

\subsection{Parameter Count Analysis}
We compare UniRM's parameter count with existing radio map baselines as well as representative foundation models from other domains, i.e., LDM~\cite{LDM} for text-to-image generation, DiffusionSAT~\cite{DiffusionSat} for satellite imagery, and SpectralGPT~\cite{SpectralGPT} for remote sensing applications. We report the parameter counts in Table~\ref{tab_para_count}. UniRM contains 0.69 B parameters, far exceeding previous radio map models, and is comparable to these foundation models. A larger model typically indicates stronger representational capacity and greater ability to capture subtle and complex data patterns. This substantial capacity enables UniRM to capture more complex propagation patterns. Moreover, with pre-training and prompt-learning strategies, UniRM can adapt to varying data distributions and tasks, establishing itself as a general foundation model for radio map construction.

\section{Conclusion}
\label{conclusion}
In this paper, we have developed UniRM, a universal large model for constructing multi-band 3D radio maps. UniRM leverages a pre-training and prompt learning framework that enables modeling to be scalable to various scenarios and frequency bands. We propose a novel prompt network to exploit and align underlying properties of various scenarios, bands, and heights. UniRM achieves STOA performance on a large radio map dataset, validating its universal ability to construct an accurate radio map. UniRM not only establishes a new state-of-the-art in radio map construction but also serves as a scalable and extensible foundation for future wireless communication applications.

UniRM still has limitations,  particularly in handling small-scale channel characteristics such as Channel State Information (CSI), which involves more complex spatial-temporal structures and propagation characteristics. The current framework primarily addresses static environments, with limited capability to capture dynamic changes caused by time-varying environments. In the future, we will focus on incorporating spatio-temporal modeling techniques to capture both spatial correlations and temporal dynamics, as well as integrating physical knowledge and environmental dynamics into the learning process.  Furthermore, we also plan to expand dataset diversity and scaling model capacity to empower UniRM to evolve toward broader wireless communication applications, including CSI prediction, beamforming optimization, and network planning. We envision UniRM as a universal foundational AI model for wireless environments, enabling efficient and intelligent next-generation communication systems.

\bibliographystyle{IEEEtran} 
\bibliography{ref}

\vskip -2\baselineskip plus -1fil

\begin{IEEEbiography}[{\includegraphics[width=1in,height=1.25in,clip,keepaspectratio]{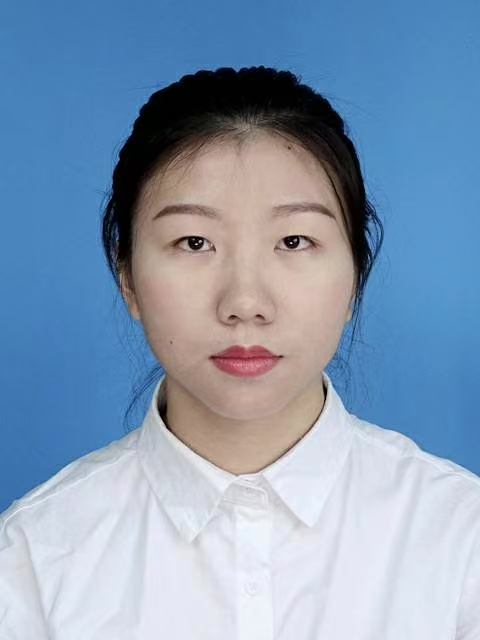}}]{Xinyue~Jiang} received her MS degree in communication engineering from Central South University, Changsha, China, in 2021. She is currently working toward the Ph.D. degree at College of Computer Science and Electronic Engineering, Hunan University, Changsha, China. Her current research interests include deep learning (DL), jamming recognition, signal processing and wireless communications.
\end{IEEEbiography}

\vskip -2\baselineskip plus -1fil

\begin{IEEEbiography}[{\includegraphics[width=1in,height=1.25in,clip,keepaspectratio]{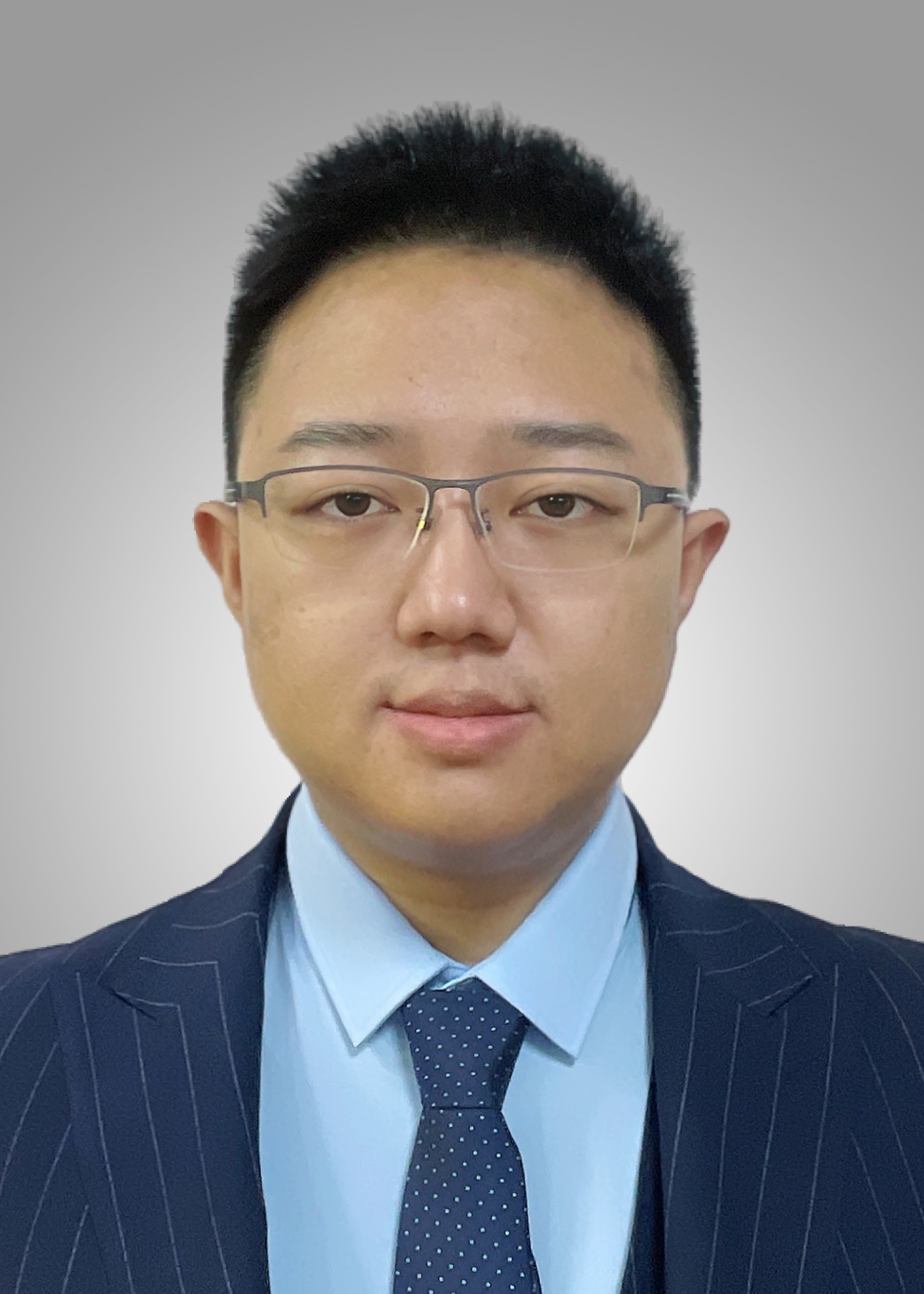}}] {Tong Li} (Member, IEEE) received the Ph.D. in Computer Science and Engineering from the Hong Kong University of Science and Technology in 2021 and the Ph.D. in Computer Science from the University of Helsinki in 2022. He is currently a Full Professor at the College of Computer Science and Electronic Engineering, Hunan University, Changsha, China. His research interests include mobile computing, wireless network digital twins, network simulation and optimization, and data-driven networking.
\end{IEEEbiography}

\vskip -2\baselineskip plus -1fil

\begin{IEEEbiography}[{\includegraphics[width=1in,height=1.25in,clip,keepaspectratio]{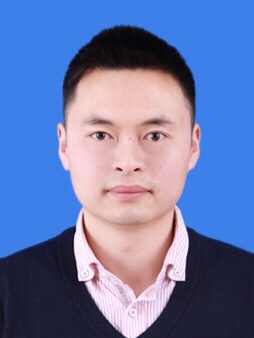}}]{Zhu Xiao} (M'12-SM'19) received the M.S. and Ph.D. degrees in communication and information systems from Xidian University, China, in 2007 and 2009, respectively. From 2010 to 2012, he was a Research Fellow with the Department of Computer Science and Technology, University of Bedfordshire, U.K. He is currently a Full Professor with the College of Computer Science and Electronic Engineering, Hunan University, China. His research interests include intelligent information processing, Internet of Vehicles and wireless communications systems. He is a senior member of the IEEE and serving as an Associated Editor for IEEE Transactions on Intelligent Transportation Systems.
\end{IEEEbiography}

\vskip -2\baselineskip plus -1fil

\begin{IEEEbiography}[{\includegraphics[width=1in,height=1.25in,clip,keepaspectratio]{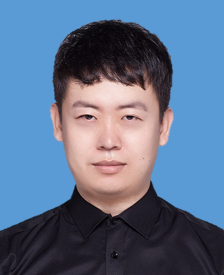}}]{Ke Chen} is currently an Associate Research Fellow with the Pengcheng Laboratory (PCL). Before joining the PCL, he was an associate professor at the School of Electronic and Information Engineering, South China University of Technology, China; and a Postdoctoral Research Fellow with the Department of Signal Processing, Tampere University of Technology, Finland. His research interests include computer vision, pattern recognition, and Spectrum Sensing.
\end{IEEEbiography}

\vskip -2\baselineskip plus -1fil

\begin{IEEEbiography}[{\includegraphics[width=1in,height=1.25in,clip,keepaspectratio]{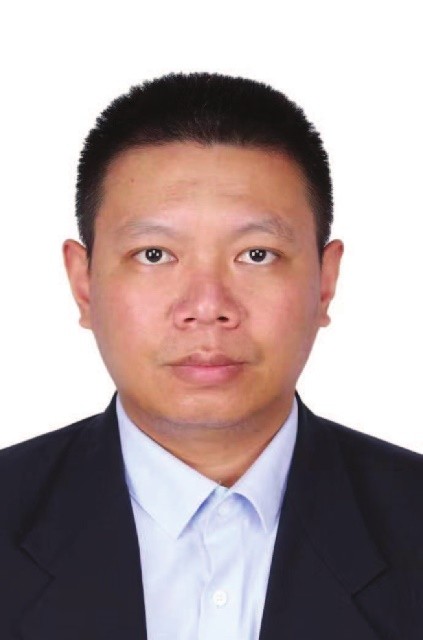}}]{Shuai Ma} received the B.S. and Ph.D. degrees in communication and information systems from Xidian University, Xi'an, China, in 2009 and 2016, respectively. From 2014 to 2015, he was a Visiting Scholar with the Department of Electrical and Computer Engineering, Texas A\&M University, College Station, TX, USA. From 2016 to 2019, he has been an associate Professor with the School of Information and Control Engineering, at the China University of Mining and Technology, Xuzhou, China. From 2019 to 2022, he worked as a Postdoctoral Fellow with Telecom Paris, France. Since 2023, he has been an Associate Researcher at Peng Cheng Laboratory, Shenzhen, China. His research interests include semantic communications, visible light communications, and network information theory. 
\end{IEEEbiography}

\vskip -2\baselineskip plus -1fil

\begin{IEEEbiography}[{\includegraphics[width=1in,height=1.25in,clip,keepaspectratio]{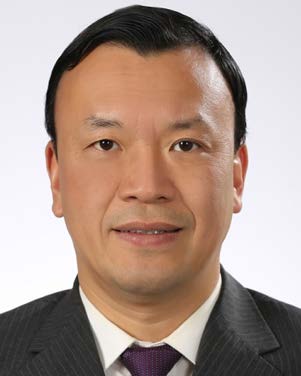}}]{Zhaocheng Wang} (Fellow, IEEE) received the B.S., M.S., and Ph.D. degrees from Tsinghua University, in 1991, 1993, and 1996, respectively. From 1996 to 1997, he was a Post-Doctoral Fellow with Nanyang Technological University, Singapore. From 1997 to 1999, he was a Research Engineer/Senior Engineer with OKI Techno Centre (Singapore) Pte. Ltd., Singapore. From 1999 to 2009, he was a Senior Engineer/Principal Engineer with Sony Deutschland GmbH, Germany. Since 2009, he has been a Professor with the Department of Electronic Engineering, Tsinghua University. His research interests include wireless communications, millimeter wave communications, optical wireless communications, and AI empowered wireless communications.
\end{IEEEbiography}

\vskip -2\baselineskip plus -1fil

\begin{IEEEbiography}[{\includegraphics[width=1in,height=1.25in,clip,keepaspectratio]{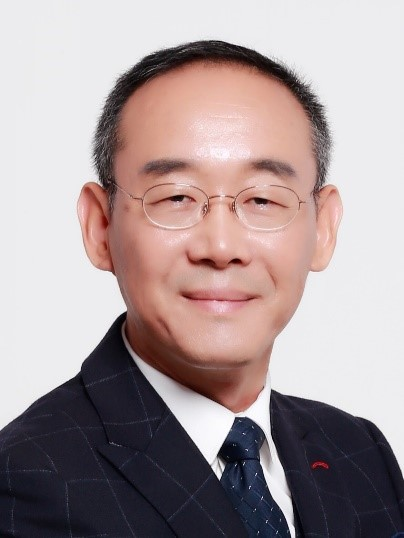}}]{Keqin Li} received a B.S. degree in computer science from Tsinghua University in 1985 and a Ph.D. degree in computer science from the University of Houston in 1990. He is a SUNY Distinguished Professor at the State University of New York and a National Distinguished Professor at Hunan University (China). He has authored or co-authored more than 1200 journal articles, book chapters, and refereed conference papers. He holds nearly 80 patents announced or authorized by the Chinese National Intellectual Property Administration. He is among the world's top few most influential scientists in parallel and distributed computing, regarding single-year impact (ranked \#2) and career-long impact(ranked \#3)based on a composite indicator of the Scopus citation database. He is listed in Scilit Top Cited Scholars(2023-2025) and is among the top 0.02\% out of over 20 million scholars worldwide based on top-cited publications in the last ten years. He is listed in ScholarGPS Highly Ranked Scholars(2022-2025) and is among the top 0.002\% out of over 30 million scholars worldwide based on a composite score of three ranking metrics for research productivity, impact, and quality in the recent five years. He received the IEEE TCCLD Research Impact Award from the IEEE CS Technical Committee on Cloud Computing in 2022and the IEEE TCSVC Research Innovation Award from the IEEE CS Technical Community on Services Computing in 2023.He won the IEEE Region 1 Technological Innovation Award(Academic) in 2023. He was a recipient of the 2022-2023 International Science and Technology Cooperation Award and the 2023 Xiaoxiang Friendship Award of Hunan Province, China. He is a Member of the SUNY Distinguished Academy. He is an AAAS Fellow, an IEEE Fellow, an AAIA Fellow, an ACIS Fellow, and an AIIA Fellow. He is a Member of the European Academy of Sciences and Arts. He is a Member of Academia Europaea (Academician of the Academy of Europe).
\end{IEEEbiography}

\vfill
\end{document}